\documentclass[aps,reprint,superscriptaddress,amsmath,amssymb,showkeys]{revtex4-2}

\usepackage{graphicx}
\usepackage{bm}
\usepackage[hidelinks]{hyperref}
\usepackage{colortbl}
\usepackage{xcolor}
\usepackage{booktabs}
\usepackage{amsmath,amssymb}
\usepackage{tikz}
\usepackage{braket}
\usepackage{multirow}

\usepackage{CJKutf8}

\usepackage{algpseudocode}

\algrenewcommand{\algorithmicrequire}{\textbf{Input:}}
\algrenewcommand{\algorithmicensure}{\textbf{Output:}}
\algrenewcommand{\algorithmicindent}{0.7em}

\newcounter{qsaalgorithm}
\renewcommand{\theqsaalgorithm}{\arabic{qsaalgorithm}}

\newenvironment{qsaalgorithm}[2][t]
{%
  \begin{figure}[#1]
  \begin{minipage}{\columnwidth}
  \refstepcounter{qsaalgorithm}
  \small
  \hrule height 0.6pt
  \vspace{3pt}
  \noindent
  \textbf{Algorithm~\theqsaalgorithm}\quad #2\par
  \vspace{3pt}
  \hrule height 0.4pt
  \vspace{3pt}
  \footnotesize
}
{%
  \vspace{3pt}
  \hrule height 0.6pt
  \end{minipage}
  \end{figure}
}

\begin{document}

\title{Quantum Spectral Adapter: Parameter-Efficient Fine-Tuning of Large Language Models via Spectral-Block Parameterized Quantum Circuits}

\author{Zhaoqun Sun}\thanks{These authors contributed equally to this work.}
\affiliation{Independent Researcher, Shanghai, China}
\email{zhaoqun.sun@hotmail.com}

\author{Ningyi Xie}\thanks{These authors contributed equally to this work.}
\affiliation{Huayi Boao (Beijing) Quantum Technology Co., Ltd., Beijing 100176, China}

\author{Jinshan Zhang}
\affiliation{Software Institute, Nanjing University, Nanjing 210093, China}

\author{Jiaqi Liu}
\affiliation{Huayi Boao (Beijing) Quantum Technology Co., Ltd., Beijing 100176, China}

\author{Wending Zhao}
\email{7420260004@bit.edu.cn}
\affiliation{School of Interdisciplinary Science, Beijing Institute of Technology, Beijing 100081, China}
\affiliation{Beijing Key Laboratory of Quantum Matter State Control and Ultra-Precision Measurement Technology, Beijing 100081, China}
\affiliation{Huayi Boao (Beijing) Quantum Technology Co., Ltd., Beijing 100176, China}
\affiliation{Huayi Boao (Hunan) Quantum Technology Co., Ltd., Hunan 410000, China}

\begin{abstract}
Spectral parameter-efficient fine-tuning exploits the spectral structure of pretrained weights to guide task-specific updates, enabling more effective use of a limited trainable parameter budget. However, broader spectral coverage increases the parameter cost of joint dense transformations. We introduce a multi-block spectral adaptation framework that partitions the leading singular directions into contiguous blocks. Its classical implementation, the Multi-Block Spectral Adapter (MBSA), employs Cayley-parameterized orthogonal transformations to adapt these blocks independently. Building on MBSA, we propose the Quantum Spectral Adapter (QSA), which uses paired parameterized quantum circuits to construct compact real-valued spectral blocks through two-sided transformations of frozen singular-value matrices. A shared initialization-compensation mechanism preserves the pretrained mapping at initialization. Experiments using classical simulation show that both methods outperform three classical and four quantum-assisted PEFT baselines on CPsyCoun dialogue-generation text-overlap metrics and on CH-R1-Math strict answer matching. MBSA achieves the lowest perplexity on all three datasets. QSA uses the fewest trainable parameters among all evaluated methods, with a 92.19\% reduction relative to MBSA at matched spectral coverage, while maintaining perplexity close to the second-best method.
\end{abstract}


\makeatletter
\let\original@footnotemark\frontmatter@footnotemark
\renewcommand{\frontmatter@footnotemark}[1]{%
    \ifnum#1=3\relax
    \else
        \original@footnotemark{#1}%
        \ifnum#1=1\relax
            \ifnum\@tempcnta=5\relax
                \textsuperscript{,\,}%
                \original@footnotemark{3}%
            \fi
        \fi
    \fi
}
\makeatother

\maketitle

\section{Introduction}
\label{sec:introduction}

Fine-tuning effectively adapts pretrained large-scale language and vision models to downstream tasks. However, the growing size of pretrained models increases the computational, memory, and storage costs of fine-tuning~\cite{ding2023parameter,han2024parameter}. For example, full-parameter fine-tuning of LLaMA-7B~\cite{llama2023llama} on 52,000 instruction-following examples has been reported to take approximately three hours on eight NVIDIA A100 GPUs, corresponding to approximately 24 GPU-hours~\cite{zhang2024llama}. In a separate image-captioning study, full fine-tuning of LLaVA-v1.5-7B~\cite{liu2024improved} on the COCO training split~\cite{lin2014microsoft} for four epochs was reported to consume 64.3\,kWh using four NVIDIA A100 GPUs~\cite{bucciarelli2024personalizing}. Repeated fine-tuning across tasks further increases computational requirements and associated energy consumption. To address this challenge, Parameter-Efficient Fine-Tuning (PEFT) freezes most pretrained weights and optimizes only a compact, task-specific set of parameters~\cite{houlsby2019parameter,hu2021lora}, thereby reducing resource requirements compared with full fine-tuning.

Among PEFT methods, reparameterization-based approaches optimize a low-dimensional representation of the model parameters during training and convert it back to standard model weights before inference, avoiding additional overhead~\cite{han2024parameter}.
Spectral approaches construct this representation in the singular bases obtained from the singular value decomposition (SVD) of pretrained weights, motivated by evidence that weight spectra change during training and that certain singular directions represent learned features and support specific model functions~\cite{martin2021implicit,merullo2024talking,cancedda2024spectral,pan2024dissecting}. Singular Vectors-guided Fine-Tuning (SVFT)~\cite{lingam2024svft} keeps the singular bases fixed and learns sparse coefficients over singular-vector outer products, allowing high-rank updates with few trainable parameters. Spectral Adapter~\cite{zhang2024spectral} focuses adaptation on the leading singular subspace, with its rotational variant, Spectral Adapter$^\mathrm{R}$, learning dense orthogonal factors. Expanding the adapted subspace quadratically increases the factor parameter count, creating a trade-off between spectral coverage and parameter efficiency.

%Recently, quantum computing has attracted growing interest in PEFT by offering an intrinsically compact representational space for fine-tuning. 
Alongside classical spectral adaptation methods, recent studies have explored quantum circuit-based approaches to PEFT, aiming to reduce the trainable parameter budget while retaining effective task adaptation. Quantum computing offers potential computational advantages for specific problems, as illustrated by Shor’s algorithms for integer factorization and discrete logarithms and Grover’s algorithm for unstructured search \cite{shor1999polynomial,grover1996fast}. Meanwhile, experimental advances in quantum error correction, including improved logical performance with increasing code size and surface-code memories operating below threshold, mark progress toward reliable quantum computation \cite{google2023suppressing,google2025quantum}. Quantum machine learning investigates quantum representations and algorithms for learning tasks \cite{biamonte2017quantum}. A widely studied approach employs Parameterized Quantum Circuits (PQCs), whose gate structures and trainable rotation angles define structured transformations optimized through a classical training loop \cite{cerezo2021variational,mitarai2018quantum,benedetti2019parameterized}. In this context, PQCs have been used either as expressive plug-in modules~\cite{roh2025quantum} or as quantum-classical parameter hypernetworks~\cite{liu2025quantum,liu2025hybrid}. Empirical results show that circuit-based parameterizations can achieve competitive downstream performance with fewer trainable parameters~\cite{koike2025quantum}.

In this work, we introduce a multi-block strategy to adapt a broader leading singular subspace with fewer trainable parameters. We partition the selected singular directions into $S$ contiguous blocks of width $r$ and apply independent left and right Cayley transformations within each block. At matched spectral coverage, the resulting Multi-Block Spectral Adapter (MBSA) reduces the trainable parameter count from $\mathcal{O}(S^{2}r^{2})$ in Spectral Adapter$^\mathrm{R}$ to $\mathcal{O}(Sr^{2})$. Building on MBSA, we present the Quantum Spectral Adapter (QSA), which uses PQCs to construct the blockwise transformations. At fixed circuit depth, QSA further reduces the trainable parameter count to $\mathcal{O}(S\log r)$.

Our main contributions are as follows:
\begin{itemize}
    \item We introduce a multi-block strategy to adapt a broader leading singular subspace. Compared with Spectral Adapter$^\mathrm{R}$, MBSA requires fewer trainable parameters for the same spectral coverage.
    \item We present QSA, which uses compact, fixed-depth PQCs to achieve the same spectral coverage as MBSA with substantially fewer trainable parameters.
    \item We validate MBSA and QSA against seven PEFT baselines in our classical-simulation experiments. For the evaluated Qwen-based 7B models \cite{DBLP:journals/corr/abs-2407-10671}, QSA uses 92.54\% fewer trainable parameters than LoRA, while MBSA and QSA both achieve better agreement with references and more accurate answer matching. Relative to the best baselines for each metric, MBSA gains 2.28 BLEU-4 points on CPsyCoun and 28 percentage points in strict accuracy on CH-R1-Math; QSA gains 1.59 points and 8 percentage points, respectively.
\end{itemize}

\section{Related Work}\label{sec:related}
%% ====================================================================
Pretraining on broad datasets enables large models to learn general-purpose representations, while downstream applications often require adaptation to specific tasks, domains, and output requirements. Fine-tuning helps align pretrained models with these application-specific needs. However, updating billions of parameters incurs substantial computational and memory costs, together with storage overhead when maintaining separate model copies for different tasks \cite{ding2023parameter,han2024parameter}. PEFT addresses these constraints by optimizing only a small subset of existing or newly introduced parameters. PEFT methods can be broadly grouped into four categories \cite{han2024parameter}: additive methods introduce trainable modules or parameters, selective methods update a subset of existing model parameters, reparameterized methods optimize compact representations of model weights or weight updates, and hybrid methods combine multiple PEFT strategies.

\subsection{Classical PEFT}
Additive PEFT introduces task-specific trainable modules or vectors while keeping pretrained weights frozen. Houlsby et al.~\cite{houlsby2019parameter} insert small modules into Transformer layers, and He et al.~\cite{he2021towards} examine their placement and connections. Alternatively, prefix-tuning~\cite{li2021prefix} and prompt tuning~\cite{lester2021power} introduce learned vectors into attention states and input embeddings, respectively. Learned vectors can also rescale activations, as in Infused Adapter by Inhibiting and Amplifying Inner Activations ((IA)$^3$)~\cite{liu2022few}. However, these components add computation when retained in the inference path~\cite{hu2021lora,liu2022few}.

Selective PEFT directly fine-tunes a subset of existing model parameters, without additional inference overhead \cite{han2024parameter}. Bias-Term Fine-Tuning (BitFit) restricts backbone updates to bias terms, motivated by the view that fine-tuning can expose knowledge already encoded in pretrained models \cite{zaken2022bitfit}. Diff Pruning learns a sparse set of task-specific weight updates through sparsity regularization \cite{guo2021parameter}. FISH Mask uses Fisher information to estimate task-specific parameter importance and selects the highest-scoring entries for updating \cite{sung2021training}.

Reparameterization-based methods introduce additional trainable parameterizations during fine-tuning, while the resulting weight updates can be absorbed into the pretrained weights for inference \cite{han2024parameter,hu2021lora}.
Low-Rank Adaptation (LoRA)~\cite{hu2021lora} uses additive low-rank updates. Subsequent variants seek a better balance between adaptation performance and parameter efficiency~\cite{zhang2023adalora,kopiczko2024vera,liu2024dora,hayou2024lora+}. Hadamard High-Rank Adaptation (HiRA) supports high-rank adaptation through elementwise modulation of pretrained weights by a learned low-rank matrix \cite{huang2025hira}. Rather than adding low-rank updates, Orthogonal Finetuning (OFT)~\cite{qiu2023controlling} adapts weights through multiplicative orthogonal transformations. Orthogonal Butterfly Finetuning (BOFT)~\cite{liu2024parameter} factorizes these orthogonal transformations to reduce their parameter count.

Within the reparameterization paradigm, recent studies have used the spectral structure of pretrained weights to guide parameter-efficient adaptation. PiSSA initializes trainable low-rank factors from the principal singular components of pretrained weights to accelerate convergence \cite{meng2024pissa}. MiLoRA instead initializes the factors from minor singular components to reduce interference with pretrained knowledge \cite{wang2025milora}. SVFT~\cite{lingam2024svft} learns sparse coefficients over singular-vector outer products, while LoRA-XS~\cite{balazy2024lora} trains a small matrix between frozen SVD-derived factors. Spectral Adapter$^\mathrm{R}$~\cite{zhang2024spectral} applies trainable orthogonal transformations to the leading left and right singular subspaces. These transformations are parameterized by dense $k \times k$ matrices, requiring $O(k^2)$ trainable parameters per side. Consequently, adapting more singular directions incurs a quadratic increase in the rotation-parameter budget.

\subsection{Quantum and Quantum-Inspired PEFT}
Quantum computing has attracted growing interest due to its potential computational advantages for specific problems, such as integer factorization \cite{shor1999polynomial}, unstructured search \cite{grover1996fast}, and linear-system solving \cite{harrow2009quantum}, alongside notable experimental progress in processor scaling and quantum error correction \cite{google2023suppressing,google2025quantum}. Despite advances in quantum error correction, hardware noise and limited qubit counts still constrain the depth and size of circuits that can be executed reliably on noisy intermediate-scale quantum (NISQ) devices \cite{preskill2018quantum,google2025quantum}. Under these constraints, variational quantum algorithms (VQAs) offer a hybrid quantum-classical framework with flexible quantum resource requirements \cite{cerezo2021variational}. VQAs use a classical optimizer to adjust the parameters of a parameterized quantum circuit (PQC) to minimize a task-specific cost estimated from circuit measurements. Recent studies have applied this framework to machine learning, including PEFT~\cite{liu2025hybrid,liu2025quantum,roh2025quantum}.

Quantum-Amplitude Embedded Adaptation (QAA)~\cite{roh2025quantum} uses a PQC to transform intermediate feature vectors during the model’s forward pass, aiming to enhance feature expressivity with a compact trainable module. It encodes these vectors in the amplitudes of a quantum state and projects the circuit readout to produce a residual update. Quantum-Train uses a PQC and a classical mapping network to generate the weights of a classical neural network from a compact trainable representation \cite{liu2025quantumtrain}. In Quantum Parameter Adaptation (QPA)~\cite{liu2025quantum}, a classical network maps circuit measurement probabilities to adaptation parameters. Optimizing the parameter generator instead of directly training the adaptation parameters reduces the trainable parameter budget while maintaining comparable or improved perplexity in the reported experiments. These parameters can be reused across inputs, allowing the adapted model to run inference entirely on classical hardware. Liu et al.~\cite{liu2025typhoon} applied QPA to an attention-based Multi-ConvGRU model for typhoon trajectory forecasting. Liu later introduced Hybrid Parameterized Quantum States (HPQS)~\cite{liu2025hybrid}, a framework that combines estimates derived from circuit measurements with those from a classical neural quantum state, aiming to mitigate statistical uncertainty from finite-shot measurements, and used it to generate LoRA weights for PEFT.

Another line of work explores quantum-inspired PEFT, without requiring quantum hardware. Quantum-PEFT \cite{koike2025quantum} seeks parameter reduction by representing additive weight updates in an SVD-like form through compact quantum-inspired parameterizations. Its Pauli parameterization requires a number of trainable parameters that grows logarithmically with matrix dimension at fixed parameterization depth. Quantum-Inspired Compound Adapters (QuIC) construct compact orthogonal weight transformations using compound matrices generated from small trainable base matrices~\cite{raj2025quic}.
QuanTA~\cite{chen2024quanta} draws on quantum circuit structure to compose local tensor operators to parameterize high-rank weight updates using classical tensor contractions. 
In tensor-network formulations, matrix product states (MPS) and matrix product operators (MPOs) represent states and operators, respectively, as chains of smaller tensors~\cite{schollwock2011density}.
Tensor networks can also be paired with quantum circuits, as in Quantum Tensor Hybrid Adaptation (QTHA)~\cite{kong2025quantum}, where MPOs compactly parameterize the adapter's linear maps and a quantum neural network processes intermediate features during the forward pass to enhance nonlinear feature modeling.

PiSSA and MiLoRA use principal and minor singular components, respectively, to initialize trainable low-rank factors \cite{meng2024pissa,wang2025milora}, whereas QSA retains fixed pretrained singular-vector bases throughout adaptation. Unlike the joint spectral rotation in Spectral Adapter$^{\mathrm{R}}$~\cite{zhang2024spectral}, the proposed multi-block design adapts distinct spectral regions independently, allowing adaptation to cover more singular directions within a limited parameter budget. QSA further combines this structure with direct quantum parameterization, using quantum circuits to define the transformations within each spectral block. QPA and HPQS generate adaptation parameters through a trainable classical mapping network \cite{liu2025quantum,liu2025hybrid}. In QSA, the circuit operators themselves act on the frozen singular-value blocks, tying the learned transformations directly to the pretrained spectral structure without an auxiliary mapping network. Quantum-PEFT also uses compact quantum-inspired parameterizations to represent additive weight updates in an SVD-like form \cite{koike2025quantum}. QSA instead transforms the reference singular-value blocks of the pretrained weights while keeping the corresponding left and right singular-vector bases fixed. Paired PQCs perform two-sided transformations to produce real-valued effective blocks, with frozen initialization compensation preserving the pretrained mapping at initialization. We further provide a Hadamard-test measurement scheme for estimating the spectral-block entries on quantum hardware. Overall, QSA bridges spectral-domain adaptation and parameterized quantum circuits through compact, blockwise transformations within fixed pretrained singular bases. %Its compactness therefore arises from both the independent spectral-block decomposition and the circuit-based representation of the block transformations.

\section{Method}\label{sec:method}
%% ====================================================================

\begin{figure*}[t]
    \centering
    \includegraphics[width=\textwidth]{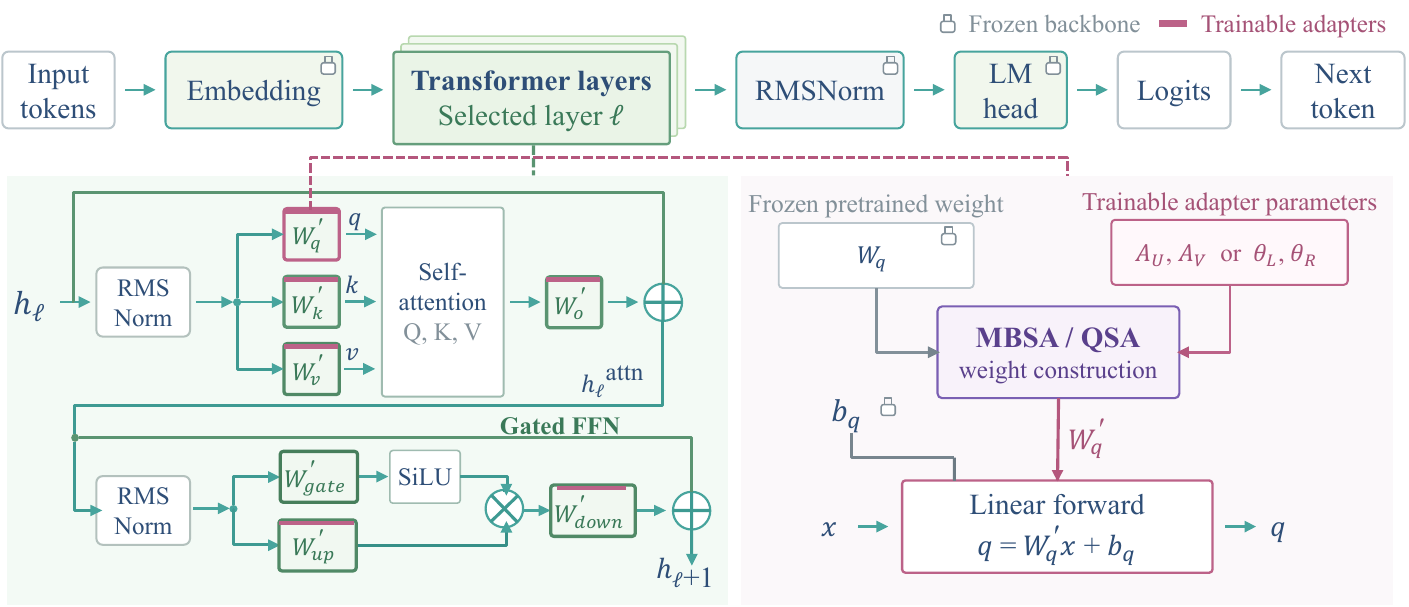}
    \caption{Weight adaptation and forward computation illustrated with a pretrained Transformer-based large language model. The top shows the overall model pipeline, from input tokens to next-token prediction, and the lower left expands a selected Transformer layer $\ell$. The seven projection types shown are adapted using MBSA or QSA: the query, key, value, and output projections in self-attention, and the gate, up, and down projections in the gated feed-forward network. For the illustrated layer, their pretrained matrices satisfy $\{W_q,W_k,W_v,W_o,W_{\mathrm{gate}},W_{\mathrm{up}},W_{\mathrm{down}}\}\subseteq\mathcal W$, where $\mathcal W$ collects the selected pretrained projection matrices across all adapted layers. Primes denote the corresponding effective adapted weights. The states $h_\ell,h_\ell^{\mathrm{attn}},h_{\ell+1}$ denote the layer input, the state after the attention residual addition, and the layer output, respectively. Root Mean Square Layer Normalization (RMSNorm) \cite{zhang2019root} precedes both sublayers. Circled $+$ and $\times$ symbols indicate residual addition and elementwise multiplication, respectively. The gated Feed Forward Network (FFN) multiplies a SiLU-activated \cite{shazeer2020glu} gate branch with the up-projection branch. The lower right illustrates effective weight construction and forward computation for a single query projection. The frozen pretrained weight $W_q$ and trainable adapter parameters ($A_U,A_V$ for MBSA or $\theta_L,\theta_R$ for QSA) jointly determine the effective weight $W'_q$. The normalized hidden state $x$ is mapped to the query vector $q$ through $q=W'_q x+b_q$, with frozen bias $b_q$, and $q$ is subsequently used in self-attention. The pretrained backbone parameters remain frozen, and only adapter parameters are optimized. Lock symbols denote frozen parameters, and pink highlights indicate trainable adapters.}
\label{fig:flow}
\end{figure*}

\begin{table}[t]
\caption{\label{tab:essential_notation}
Essential notation for MBSA and QSA.}
\small
\setlength{\tabcolsep}{2pt}

\begin{ruledtabular}
\begin{tabular}{lcl}

\textbf{Category}
& \textbf{Symbol}
& \textbf{Definition} \\
\colrule

\parbox[t]{0.19\columnwidth}{
\raggedright Weight selection
}
& \parbox[t]{0.20\columnwidth}{
\centering $\mathcal W$
}
& \parbox[t]{0.53\columnwidth}{
\raggedright
Set of pretrained weight matrices of affine layers
selected for adaptation.
} \\[4pt]

\parbox[t]{0.19\columnwidth}{
\raggedright Dimensions and indices
}
& \parbox[t]{0.20\columnwidth}{
\centering $m,n,p$
}
& \parbox[t]{0.53\columnwidth}{
\raggedright
Output and input dimensions, with thin-SVD size
$p=\min(m,n)$.
} \\[2pt]

& \parbox[t]{0.20\columnwidth}{
\centering $S,r,s$
}
& \parbox[t]{0.53\columnwidth}{
\raggedright
Block count, width, and index;
$Sr\le p$ and $1\le s\le S$.
} \\[4pt]

\parbox[t]{0.19\columnwidth}{
\raggedright Circuit configuration
}
& \parbox[t]{0.20\columnwidth}{
\centering $d,L$
}
& \parbox[t]{0.53\columnwidth}{
\raggedright
Padded dimension $d=2^{\lceil\log_2 r\rceil}$
and number of repeated PQC layers.
} \\[4pt]

\parbox[t]{0.19\columnwidth}{
\raggedright Frozen quantities
}
& \parbox[t]{0.20\columnwidth}{
\centering $W,b,W_{\mathrm{rest}}$
}
& \parbox[t]{0.53\columnwidth}{
\raggedright
Pretrained weight $W\in\mathcal W$, bias,
and unselected spectral remainder;
$W,W_{\mathrm{rest}}\in\mathbb{R}^{m\times n}$
and $b\in\mathbb{R}^{m}$.
} \\[2pt]

& \parbox[t]{0.20\columnwidth}{
\centering $U_s,V_s$
}
& \parbox[t]{0.53\columnwidth}{
\raggedright
Left and right singular-vector bases of block $s$,
of sizes $m\times r$ and $n\times r$.
} \\[2pt]

& \parbox[t]{0.20\columnwidth}{
\centering $\Sigma_s,\overline{\Sigma}_s$
}
& \parbox[t]{0.53\columnwidth}{
\raggedright
Reference singular-value block ($r\times r$)
and its zero-padded form ($d\times d$).
} \\[4pt]

\parbox[t]{0.19\columnwidth}{
\raggedright Trainable parameters
}
& \parbox[t]{0.20\columnwidth}{
\centering $\theta_s,\boldsymbol{\theta}$
}
& \parbox[t]{0.53\columnwidth}{
\raggedright
Block parameters and their collection,
$\boldsymbol{\theta}=\{\theta_s\}_{s=1}^{S}$.
} \\[2pt]

& \parbox[t]{0.20\columnwidth}{
\centering $A_{U,s},A_{V,s}$
}
& \parbox[t]{0.53\columnwidth}{
\raggedright
MBSA parameter matrices, each of size $r\times r$,
with $\theta_s=(A_{U,s},A_{V,s})$.
} \\[2pt]

& \parbox[t]{0.20\columnwidth}{
\centering
$\theta_{\mathrm{L},s},\theta_{\mathrm{R},s}$
}
& \parbox[t]{0.53\columnwidth}{
\raggedright
QSA angle vectors, each containing
$(2L+1)\lceil\log_2 r\rceil$ angles,
with $\theta_s=(\theta_{\mathrm{L},s},\theta_{\mathrm{R},s})$.
} \\[4pt]

\parbox[t]{0.19\columnwidth}{
\raggedright Initialization references
}
& \parbox[t]{0.20\columnwidth}{
\centering
$\theta_s^{(0)}$\\
$\widetilde{B}_s(\theta_s^{(0)})$
}
& \parbox[t]{0.53\columnwidth}{
\raggedright
Initial parameter values and the corresponding
frozen raw-block snapshot.
} \\[4pt]

\parbox[t]{0.19\columnwidth}{
\raggedright Derived quantities
}
& \parbox[t]{0.20\columnwidth}{
\centering
$R_{U,s}^{\mathrm{cl}},R_{V,s}^{\mathrm{cl}}$\\
$\mathcal{U}_{\mathrm{L},s},\mathcal{U}_{\mathrm{R},s}$
}
& \parbox[t]{0.53\columnwidth}{
\raggedright
Cayley-parameterized orthogonal factors ($r\times r$)
and PQC unitaries ($d\times d$), respectively.
} \\[2pt]

& \parbox[t]{0.20\columnwidth}{
\centering $\widetilde{B}_s,B_s$
}
& \parbox[t]{0.53\columnwidth}{
\raggedright
Raw and initialization-compensated spectral blocks,
both of size $r\times r$.
} \\[2pt]

& \parbox[t]{0.20\columnwidth}{
\centering $W',\Delta W$
}
& \parbox[t]{0.53\columnwidth}{
\raggedright
Effective weight and adaptation update,
with $\Delta W=W'-W$;
both of size $m\times n$.
} \\

\end{tabular}
\end{ruledtabular}
\end{table}
Let $\mathcal{W}$ denote the set of selected pretrained weight matrices of affine layers. We consider reparameterization-based PEFT of $W\in\mathcal W$, with Fig.~\ref{fig:flow} illustrating the selected projection matrices and their input–output connections using a Transformer-based large language model as an example. The corresponding pretrained affine layer is written as $f_0(x)=Wx+b$, with $x\in\mathbb{R}^n$, $W\in\mathbb{R}^{m\times n}$, and $b\in\mathbb{R}^m$. The pretrained weight $W$ and bias $b$ remain frozen, while adapter parameters $\boldsymbol{\theta}$ induce a weight update $\Delta W(\boldsymbol{\theta})$. 
The effective weight matrix $W'\boldsymbol{\theta}$ of the adapted layer is defined as
\begin{equation}\label{eq:effective-weight-intro}
W'(\boldsymbol{\theta})=W+\Delta W(\boldsymbol{\theta}).
\end{equation}

\begin{figure*}[t]
    \centering
    \includegraphics[width=\textwidth]{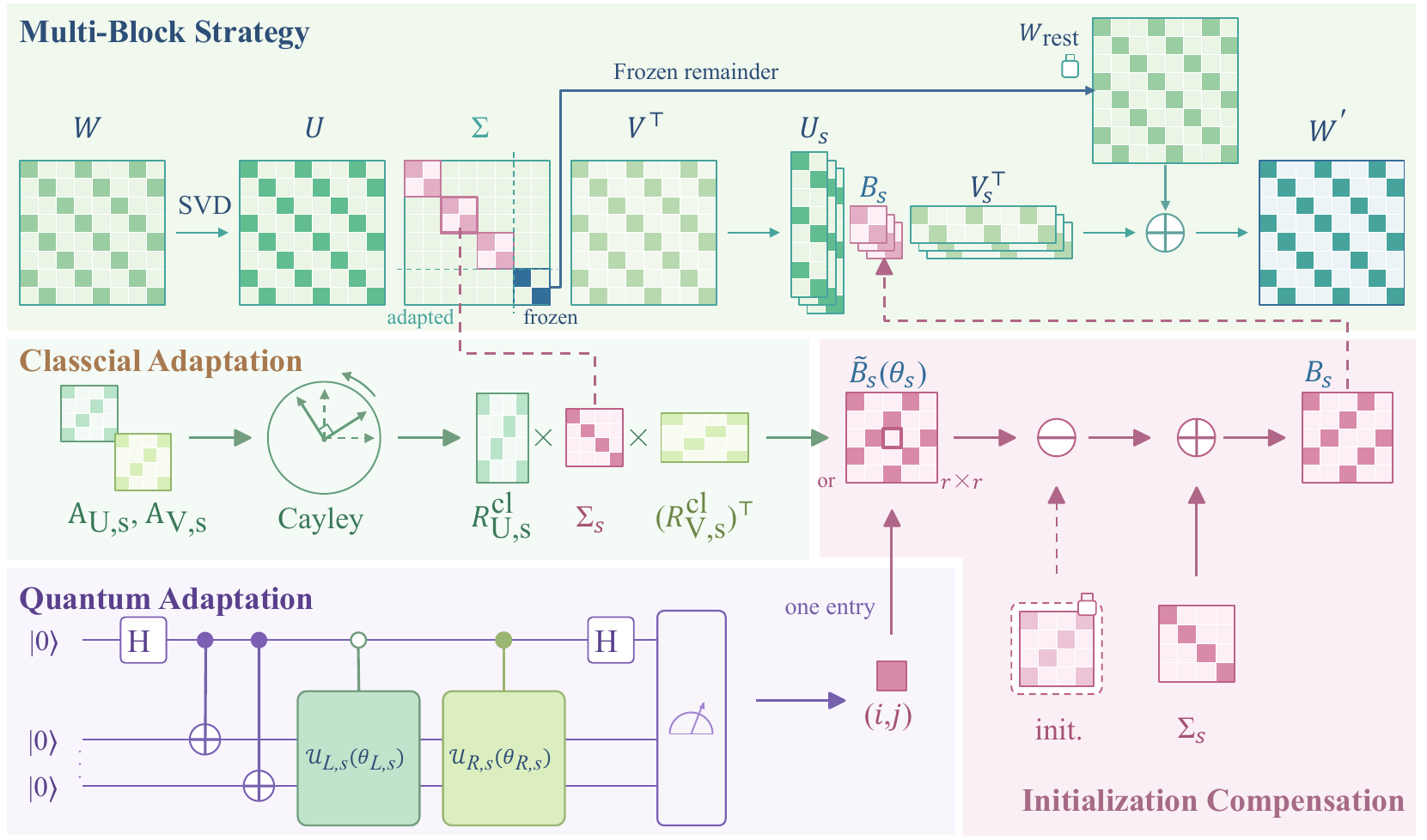}
    \caption{Overview of the shared multi-block spectral adaptation framework. The pretrained weight matrix $W$ is decomposed by SVD, and its leading singular directions are partitioned into spectral blocks. The singular-vector bases $U_s$ and $V_s$, singular-value blocks $\Sigma_s$, and remainder $W_{\mathrm{rest}}$ remain frozen. The classical branch constructs each raw block $\widetilde B_s(\theta_s)$ using Cayley-parameterized orthogonal transformations. QSA instead uses two independently parameterized circuit unitaries to perform a two-sided transformation of the singular-value block, taking its real-valued leading submatrix as the raw block. The quantum circuit schematically illustrates entry-wise Hadamard-test readout using singular-value-weighted joint measurements. Shared initialization compensation subtracts the frozen initial raw block and adds $\Sigma_s$ to obtain the effective block $B_s$, ensuring $W'(\boldsymbol{\theta}^{(0)})=W$. The effective blocks are combined with the frozen bases and remainder to reconstruct $W'$.}
\label{fig:overview}
\end{figure*}

In Section~\ref{sec:spectral-blocks}, we introduce the classical Multi-Block Spectral Adapter (MBSA), which partitions selected singular directions into blocks and adapts each block independently using dense trainable matrices. We then introduce QSA in Section~\ref{sec:qsa} to further reduce the trainable parameter count by replacing these dense matrix parameters with PQC angles. The two methods share a reconstruction framework with frozen singular-vector bases and singular-value matrices, as summarized in Fig.~\ref{fig:overview}. Table~\ref{tab:essential_notation} lists the notation used throughout the framework.

\subsection{Multi-Block Spectral Adaptation}
\label{sec:spectral-blocks}

Let $p=\min(m,n)$ denote the number of singular components in the thin SVD of the pretrained weight matrix $W\in\mathbb{R}^{m\times n}$. The SVD is expressed as
\begin{equation}
\label{eq:svd}
W=U\Sigma V^\top
=\sum_{i=1}^{p}\sigma_i u_i v_i^\top,
\end{equation}
where $U\in\mathbb{R}^{m\times p}$ and $V\in\mathbb{R}^{n\times p}$ contain the left and right singular vectors, respectively, and $\Sigma\in\mathbb{R}^{p\times p}$ is the diagonal matrix of singular values. The singular values are arranged in descending order, such that $\sigma_1\geq\cdots\geq\sigma_p\geq0$.

To broaden spectral coverage while limiting the trainable parameter budget, we partition the leading $Sr$ singular directions into $S$ contiguous blocks, each of width $r$, where $Sr\leq p$. For the $s$-th block, where $s\in\{1,2,\dots,S\}$, its singular-vector and singular-value matrices are
\begin{equation}
\label{eq:block-components}
\begin{aligned}
U_s
&=[u_{(s-1)r+1},\ldots,u_{sr}]
\in\mathbb{R}^{m\times r},\\
\Sigma_s
&=\operatorname{diag}
(\sigma_{(s-1)r+1},\ldots,\sigma_{sr})
\in\mathbb{R}^{r\times r},\\
V_s
&=[v_{(s-1)r+1},\ldots,v_{sr}]
\in\mathbb{R}^{n\times r}.
\end{aligned}
\end{equation}
The remaining singular components are retained in a frozen residual term:
\begin{equation}
\label{eq:residual}
W_{\mathrm{rest}}
=
\sum_{i=Sr+1}^{p}
\sigma_i u_i v_i^\top.
\end{equation}
Consequently, the original weight matrix admits the exact decomposition
\begin{equation}
\label{eq:blocks}
W=
W_{\mathrm{rest}}
+\sum_{s=1}^{S}U_s\Sigma_sV_s^\top.
\end{equation}
Here, the selected spectral blocks contain the leading $Sr$ singular directions, whereas $W_{\mathrm{rest}}$ retains all remaining components. The singular-vector bases, singular values, and residual component remain frozen during adaptation.

We adapt the selected spectral components by replacing each frozen singular-value matrix $\Sigma_s$ with an effective block $B_s(\theta_s)\in\mathbb{R}^{r\times r}$, parameterized by $\theta_s$. The resulting adapted weight matrix is
\begin{equation}
    W'(\boldsymbol{\theta})=
W_{\mathrm{rest}}
+\sum_{s=1}^{S}U_sB_s(\theta_s)V_s^\top,\label{eq:shared-reconstruction}
\end{equation}
where $\boldsymbol{\theta} = \{\theta_1,\theta_2,\dots,\theta_S\}$. The corresponding weight update is then
\begin{align}
\Delta W(\boldsymbol{\theta})
&=W'(\boldsymbol{\theta})-W\notag\\
&=
\sum_{s=1}^{S}
U_s\bigl(B_s(\theta_s)-\Sigma_s\bigr)V_s^\top.
\notag
\end{align}
To preserve the pretrained weight matrix at initialization, we construct each effective spectral block as 
\begin{equation}
\label{eq:shared-compensation}
B_s(\theta_s)
=
\widetilde B_s(\theta_s)
-
\widetilde B_s(\theta_s^{(0)})
+\Sigma_s,
\end{equation}
where $\widetilde B_s(\theta_s)$ is the raw spectral block before initialization compensation and $\boldsymbol{\theta}^{(0)}=\{\theta_1^{(0)},\theta_2^{(0)},\dots,\theta_S^{(0)}\}$ collects the initial parameter values. Each raw initialization snapshot $\widetilde B_s(\theta_s^{(0)})$ is evaluated once and kept frozen throughout training. Initialization compensation ensures that $\Delta W(\boldsymbol{\theta}^{(0)})=0$ and $W'(\boldsymbol{\theta}^{(0)})=W$. The weight update can therefore be rewritten as
\begin{equation}
\Delta W(\boldsymbol{\theta})=\sum_{s=1}^{S}U_s\left[\widetilde B_s(\theta_s)-\widetilde B_s(\theta_s^{(0)})\right]V_s^\top.
\end{equation}
This reconstruction provides a shared framework (summarized in Algorithm~\ref{alg:mbsa-qsa}) for the proposed MBSA and QSA, 
%for the proposed classical and quantum adapters
which differ in how the raw spectral blocks $\widetilde B_s(\theta_s)$ are parameterized. 

\begin{qsaalgorithm}[t]
{Multi-Block Spectral Adaptation Framework for MBSA and QSA}
\label{alg:mbsa-qsa}
\begin{algorithmic}[1]
\Require Pretrained model and training data; selected weights $\mathcal W$;
block count $S$ and width $r$.
\Ensure Adapted model.
\ForAll{$W\in\mathcal W$}
    \State Compute the SVD $W=U\Sigma V^\top$.
    \State Partition the leading $Sr$ singular directions
    into $S$ contiguous blocks
    $\{U_s,\Sigma_s,V_s\}_{s=1}^{S}$,
    each of width $r$.
    \State $W_{\mathrm{rest}}\gets W-\sum_{s=1}^{S}U_s\Sigma_sV_s^\top$.
    \State Initialize $\theta_s^{(0)}$,
    for $s=1,\ldots,S$:
    
    \Statex
    \hspace{\algorithmicindent}
    $\bullet$ MBSA: $A_{U,s}^{(0)},A_{V,s}^{(0)}\gets 0_{r\times r}$; $\theta_s^{(0)}\gets(A_{U,s}^{(0)},A_{V,s}^{(0)})$.

    \Statex
    \hspace{\algorithmicindent}
    $\bullet$ QSA: Randomly sample $\theta_{\mathrm L,s}^{(0)},\theta_{\mathrm R,s}^{(0)}$;
    $\theta_s^{(0)}\gets(\theta_{\mathrm L,s}^{(0)},\theta_{\mathrm R,s}^{(0)})$.

    \Statex
    \hspace{\algorithmicindent}
    Zero-pad $\Sigma_s$ to dimension $d=2^{\lceil\log_2 r\rceil}$, obtaining $\overline{\Sigma}_s$.

    \State
    $\theta_s\gets\theta_s^{(0)}$; evaluate and cache $\widetilde B_s(\theta_s^{(0)})$, for all $s$.
\EndFor

\For{each training epoch}
    \For{each minibatch}
        \ForAll{$W\in\mathcal W$}
            \For{$s=1,\ldots,S$}
                \If{MBSA}
                    \State
                    $R_{U,s}^{\mathrm{cl}}, R_{V,s}^{\mathrm{cl}} \gets R^{\mathrm{cl}}(A_{U,s}), R^{\mathrm{cl}}(A_{V,s})$ (Eqs.~\eqref{eq:cayley}--\eqref{eq:classical-factors}).

                    \State
                    $\widetilde B_s\gets R_{U,s}^{\mathrm{cl}}\Sigma_s (R_{V,s}^{\mathrm{cl}})^\top$ (Eq.~\eqref{eq:classical-block}).

                \Else
                    \State
                    $\widetilde B_s\gets \left[ \operatorname{Re} \left( \mathcal U_{\mathrm L,s}^{\dagger} \overline{\Sigma}_s \mathcal U_{\mathrm R,s} \right) \right]_{r\times r}$ (Eq.~\eqref{eq:qsa}); 
                    \State
                    Optionally estimate its entries through Hadamard-test measurements (Eq.~\eqref{eq:monte-carlo}).
                \EndIf

                \State
                $B_s\gets \widetilde B_s -\widetilde B_s(\theta_s^{(0)}) +\Sigma_s$ (Eq.~\eqref{eq:shared-compensation}).

            \EndFor

            \State
            $W'\gets W_{\mathrm{rest}} +\sum_{s=1}^{S}U_sB_sV_s^\top$ (Eq.~\eqref{eq:shared-reconstruction}).

        \EndFor

        \State Compute the task loss $\mathcal L$ with the adapted model and obtain $\partial\mathcal L/\partial B_s$ by classical backpropagation.

        \State Obtain $\nabla_{\theta_s}\widetilde B_{s;i,j}$, for all $W,s,i,j$:

        \Statex
        \hspace{\algorithmicindent}
        $\bullet$ MBSA / exact QSA: Differentiate the raw-block matrix expressions automatically.

        \Statex
        \hspace{\algorithmicindent}
        $\bullet$ QSA hardware: Estimate derivatives through parameter-shift measurements (Eqs.~\eqref{eq:shift-term}--\eqref{eq:shift-rule}).

        \State
        $\displaystyle \nabla_{\theta_s}\mathcal L \gets \sum_{i,j=0}^{r-1} \frac{\partial\mathcal L}{\partial B_{s;i,j}}  \nabla_{\theta_s}\widetilde B_{s;i,j}$, for all $W,s$.

        \State
        $\nabla_{\boldsymbol{\theta}}\mathcal L \gets \{\nabla_{\theta_s}\mathcal L\}_{s=1}^{S}$, for each $W$.

        \State
        $\boldsymbol{\theta}\gets \operatorname{AdamW} (\boldsymbol{\theta}, \nabla_{\boldsymbol{\theta}}\mathcal L)$, jointly for all $W\in\mathcal W$.
    \EndFor

\EndFor

\State Construct the final $\{W'(\boldsymbol{\theta})\}_{W\in\mathcal W}$ from the trained parameters and
\Return the adapted model.

\end{algorithmic}
\end{qsaalgorithm}

For MBSA, we construct each raw spectral block using two-sided orthogonal transformations of the frozen singular-value matrix $\Sigma_s$. We generate the left and right transformations by applying the Cayley parameterization to two trainable matrices, $A_{U,s},A_{V,s}\in\mathbb{R}^{r\times r}$, respectively. For a parameter matrix $A\in\{A_{U,1},A_{V,1},\dots,A_{U,S},A_{V,S}\}$, we define its skew-symmetric component as
\begin{equation}
\label{eq:skew}
H(A)=\frac{A-A^\top}{2},
\end{equation}
which satisfies
\begin{equation}
    H(A)^\top=-H(A).
\end{equation}
The Cayley transform maps this skew-symmetric matrix to an orthogonal matrix with determinant one:
\begin{equation}
\label{eq:cayley}
R^{\mathrm{cl}}(A)
=
\bigl(I_r-H(A)\bigr)
\bigl(I_r+H(A)\bigr)^{-1}
\in\mathrm{SO}(r),
\end{equation}
where $I_r$ denotes the $r\times r$ identity matrix. Because $H(A)$ is skew-symmetric, $I_r+H(A)$ is nonsingular, so the transformation is well-defined. Applying this mapping independently to the trainable matrices in each spectral block yields
\begin{equation}
\label{eq:classical-factors}
R_{U,s}^{\mathrm{cl}}=R^{\mathrm{cl}}(A_{U,s}),\; R_{V,s}^{\mathrm{cl}}=R^{\mathrm{cl}}(A_{V,s}),\;s=1,2,\dots,S.
\end{equation}
The two orthogonal factors act on the left and right of the frozen singular-value matrix, respectively, producing the raw classical spectral block:
\begin{equation}
\label{eq:classical-block}
\widetilde{B}_s^{\mathrm{cl}}(\theta_s)
=
R_{U,s}^{\mathrm{cl}}\,
\Sigma_s\,
\bigl(R_{V,s}^{\mathrm{cl}}\bigr)^\top.
\end{equation}
Here, $\theta_s=(A_{U,s},A_{V,s})$ collects the trainable parameters of block $s$. We initialize $A_{U,s}$ and $A_{V,s}$ to zero for all $s$, yielding identity Cayley factors and $\widetilde B_s^{\mathrm{cl}}(\theta_s^{(0)})=\Sigma_s$. The initialization compensation term therefore vanishes, so $B_s^{\mathrm{cl}}(\theta_s)=\widetilde B_s^{\mathrm{cl}}(\theta_s)$ throughout training.

MBSA extends Spectral Adapter$^{\mathrm{R}}$ and reduces to its original formulation when $S=1$. Spectral Adapter$^{\mathrm{R}}$ adapts the selected singular directions jointly within a single block. To cover the same leading $Sr$ singular directions as MBSA, it requires two dense trainable matrices of size $(Sr)\times(Sr)$. Counting all entries in these matrices gives the trainable parameter count for Spectral Adapter$^{\mathrm{R}}$:
\begin{equation}
\label{eq:sa-parameter-count}
P_{\mathrm{SA}}
=
2(Sr)^2
=
2S^2r^2.
\end{equation}
In contrast, MBSA independently parameterizes each of the $S$ spectral blocks using two trainable dense $r\times r$ matrices, yielding the trainable parameter count:
\begin{equation}
\label{eq:mb-parameter-count}
P_{\mathrm{MB}}
=
2Sr^2.
\end{equation}
At matched spectral coverage, MBSA therefore uses $1/S$ of the trainable parameters required by Spectral Adapter$^{\mathrm{R}}$.

\subsection{Quantum Spectral Adaptation}
\label{sec:qsa}
Building on the shared multi-block reconstruction framework, QSA parameterizes each spectral block using two $\lceil\log_2 r\rceil$-qubit PQCs with separate trainable parameter sets $\theta_{\mathrm L,s}$ and $\theta_{\mathrm R,s}$, and their corresponding unitary matrices are denoted by $\mathcal U_{\mathrm L,s}(\theta_{\mathrm L,s})$ and $\mathcal U_{\mathrm R,s}(\theta_{\mathrm R,s})$, respectively. The raw adapted spectral block is then defined as
\begin{equation}
\widetilde B_s^{\mathrm{qu}}(\theta_s)=\left[\operatorname{Re}\!\left(\mathcal U_{\mathrm L,s}^{\dagger}(\theta_{\mathrm L,s})\overline\Sigma_s\mathcal U_{\mathrm R,s}(\theta_{\mathrm R,s})\right)\right]_{r\times r},\label{eq:qsa}
\end{equation}
where $\theta_s=(\theta_{\mathrm L,s},\theta_{\mathrm R,s})$, $\overline\Sigma_s$ is obtained by zero-padding $\Sigma_s$ to dimension $d\times d$ with $d=2^{\lceil\log_2 r\rceil}$, and $[\cdot]_{r\times r}$ denotes the upper-left $r\times r$ submatrix. When $r$ is a power of two, $\overline\Sigma_s=\Sigma_s$ and no truncation is required. The real part is taken elementwise after the complete two-sided unitary transformation.

\begin{figure*}[t]
    \centering
    \includegraphics[width=0.75\linewidth]{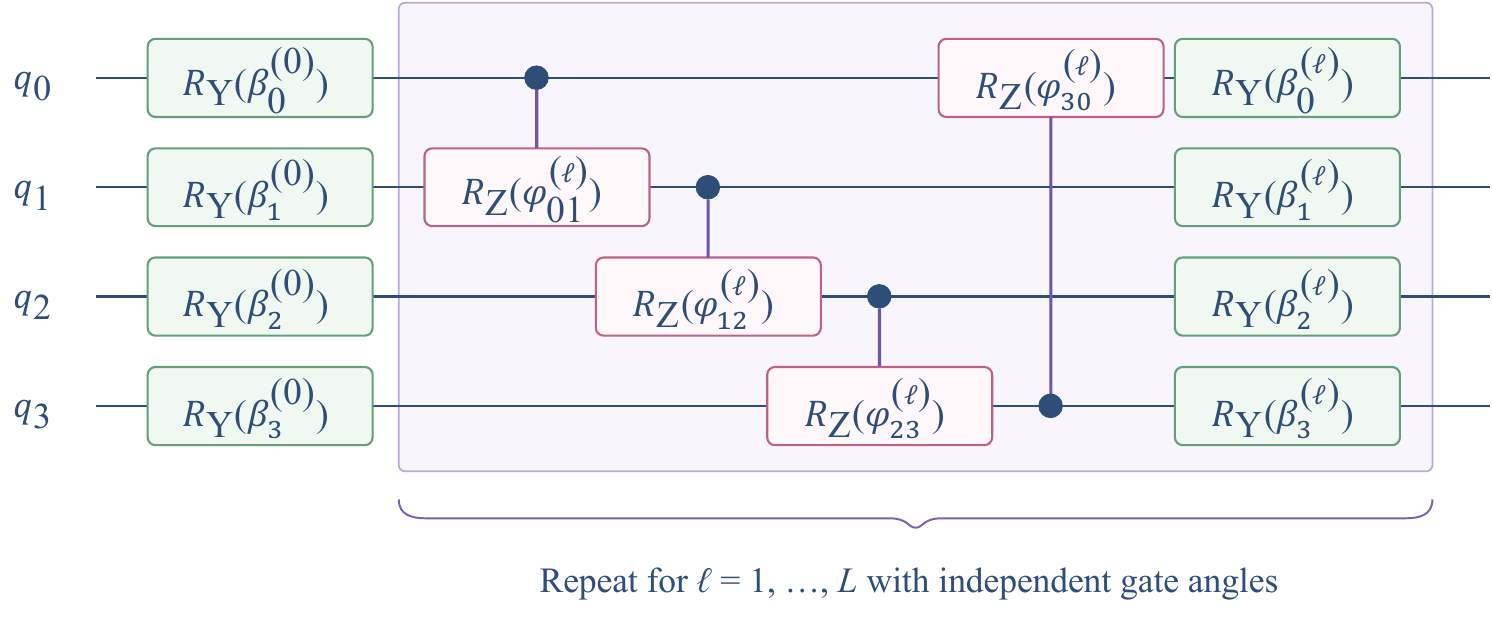}
    \caption{4-qubit PQC architecture. The circuit begins with $R_Y$ rotations parameterized by $\beta_t^{(0)}$, $t=0,1,2,3$. Each repeated layer $\ell$ contains 4 controlled-$R_Z$ gates followed by 4 $R_Y$ rotations. The controlled-$R_Z$ gates are applied in the order $(0,1)$, $(1,2)$, $(2,3)$, and $(3,0)$, where $(t,u)$ specifies the control and target qubits, and $\phi_{tu}^{(\ell)}$ denotes the corresponding trainable angle.
    The angles $\beta_t^{(\ell)}$ parameterize the $R_Y$ rotation on qubit $q_t$. The bracketed layer is repeated for $\ell=1,\ldots,L$, with independent angles.}
    \label{fig:pqc_arch}
\end{figure*}

All PQCs share the architecture, illustrated by the 4-qubit example in Fig.~\ref{fig:pqc_arch}. Each circuit begins with parameterized $R_Y$ rotations on all qubits, followed by $L$ repeated layers. Within each layer, we apply parameterized controlled-$R_Z$ gates arranged in a ring, with each qubit controlling a rotation on the next and the last controlling a rotation on the first. Another set of $R_Y$ rotations completes the layer. We assign independent trainable angles to all gates across layers, branches, and spectral blocks. Each PQC contains $(L+1)\lceil\log_2 r\rceil$ trainable angles for the $R_Y$ rotations and $L\lceil\log_2 r\rceil$ for the controlled-$R_Z$ gates. With $S$ spectral blocks and two PQCs per block, the total number of trainable parameters used by QSA to adapt $W$ is
\begin{equation}
    P_{\mathrm{QSA}} = 2S(2L+1)\lceil\log_2 r\rceil.
\end{equation}

In this work, we simulate $\widetilde B_s^{\mathrm{qu}}$ by directly evaluating its defining matrix expression (Eq. (\ref{eq:qsa})). Constructing the two circuit unitaries requires $\mathcal{O}(Lr^2\log r)$ operations, followed by $\mathcal{O}(r^3)$ operations using conventional dense matrix multiplication. The total cost of this explicit classical implementation is therefore $\mathcal{O}(Lr^2\log r+r^3)$. For training, gradients are obtained by automatic differentiation through this matrix computation.

Here, we also provide a prospective quantum-hardware implementation that uses the Hadamard test to estimate the raw spectral block $\widetilde B_s^{\mathrm{qu}}(\theta_s)$ entry by entry.
%The raw spectral block $\widetilde B_s^{\mathrm{qu}}(\theta_s)$ can be estimated entry by entry using a Hadamard test. 
Each entry takes the form
\begin{equation}
    \widetilde B_{s;i,j}^{\mathrm{qu}}(\theta_s) = \operatorname{Re}\!\left[ \braket{ i| \mathcal U_{\mathrm L,s}^{\dagger}(\theta_{\mathrm L,s}) \overline\Sigma_s \mathcal U_{\mathrm R,s}(\theta_{\mathrm R,s}) |j}  \right], \; 0\le i,j<r,
\end{equation}
where $\ket{i}$ and $\ket{j}$ are computational-basis states. For a selected pair $(i,j)$, we introduce an ancillary qubit and conditionally prepare the two circuit outputs to obtain
\begin{equation}
    \ket{\Psi_{s;i,j}} = \frac{1}{\sqrt2} \left( \ket{0}_{\mathrm{anc}}\mathcal U_{\mathrm L,s}(\theta_{\mathrm L,s})\ket{i} + |1\rangle_{\mathrm{anc}}\mathcal U_{\mathrm R,s}(\theta_{\mathrm R,s})|j\rangle \right),
\end{equation}
The desired entry is encoded in the expectation value of $X_{\mathrm{anc}}\otimes\overline\Sigma_s$, where $X_{\mathrm{anc}}$ denotes the Pauli-$X$ observable on the ancillary qubit. Specifically,
\begin{equation}
    \braket{\Psi_{s;i,j}| X_{\mathrm{anc}}\otimes\overline\Sigma_s |\Psi_{s;i,j}} = \widetilde B_{s;i,j}^{\mathrm{qu}}.
\end{equation}
Since $\overline\Sigma_s$ is diagonal, this expectation can be evaluated from computational-basis measurements of both registers after applying a Hadamard gate to the ancilla. Let $b\in\{0,1\}$ and $k\in\{0,\ldots,d-1\}$ denote the respective measurement outcomes. Their joint probability is
\begin{equation}
\begin{aligned}
    & \left| \braket{b,k| (H_{\mathrm{anc}}\otimes I_d) |\Psi_{s;i,j}} \right|^2 \\
    = & \frac14 \left| \braket{k|\mathcal U_{\mathrm L,s}(\theta_{\mathrm L,s})|i} + (-1)^b\braket{ k|\mathcal U_{\mathrm R,s}(\theta_{\mathrm R,s})|j} \right|^2,
\end{aligned}
\end{equation}
Under this joint measurement distribution, the expectation of $(-1)^b\overline\Sigma_{s;k,k}$ satisfies
\begin{equation}
    \begin{aligned}
    &\mathbb E\!\left[(-1)^b\overline\Sigma_{s;k,k}\right]\\
    =& \sum_{b=0}^{1}\sum_{k=0}^{d-1} (-1)^b\overline\Sigma_{s;k,k} \left| \braket{b,k| (H_{\mathrm{anc}}\otimes I_d) |\Psi_{s;i,j}} \right|^2 \\
    =& \operatorname{Re}\!\left[ \braket{ i|\mathcal U_{\mathrm L,s}^{\dagger} \overline\Sigma_s \mathcal U_{\mathrm R,s}|j} \right] \\
    =& \widetilde B_{s;i,j}^{\mathrm{qu}}.
    \end{aligned}
\end{equation}

Monte Carlo averaging over $N_{ij}$ independent measurement outcomes, $\{b_t,k_t\}_{t=1}^{N_{ij}}$, therefore gives
\begin{equation}
    \widetilde B_{s;i,j}^{\mathrm{qu}} \approx \frac{1}{N_{ij}} \sum_{t=1}^{N_{ij}} (-1)^{b_t}\overline\Sigma_{s;k_t,k_t}. \label{eq:monte-carlo}
\end{equation}
Repeating this calculation for all $0\le i,j<r$ yields an estimate of the complete raw spectral block. Given a target absolute root-mean-square error $\epsilon$ per entry, $N_{ij}=O(\sigma_{\max,s}^2/\epsilon^{2})$ shots per entry suffice, where $\sigma_{\max,s}$ denotes the largest singular value of $\Sigma_s$. Each circuit execution requires $\mathcal{O}(L\log r)$ logical gates, giving a total gate complexity of  $\mathcal{O}(\sigma_{\max,s}^2Lr^2\log r/\epsilon^2)$ for estimating the complete block.

The same measurement procedure also enables estimation of the block-entry gradients. The controlled rotations used in the Hadamard test can be decomposed as
\begin{equation}
    \mathrm C[R_P(\theta)] = R_P\!\left(\frac{\theta}{2}\right) \mathrm C[X]\, R_P\!\left(-\frac{\theta}{2}\right) \mathrm C[X], \; P\in\{Y,Z\},
\end{equation}
where $R_P(\phi)=e^{-i\phi P/2}$ and $\mathrm C[U]$ applies $U$ when the specified control condition is satisfied and acts as the identity otherwise. The controlled Pauli-$X$ operation $\mathrm C[X]$ is parameter-independent.

Each original angle $\theta$ produces two elementary angles, $\varphi_1=\theta/2$ and $\varphi_2=-\theta/2$. With all other elementary angles fixed, write the decomposed preparation of the previously defined state as $\ket{\Psi_{s;i,j}(\varphi_1,\varphi_2)}$. Let $\ket{\Psi_{s;i,j}^{\nu,\pm}}$ denote the state obtained by shifting only $\varphi_\nu$ by $\pm\pi/2$ in this preparation. Define
\begin{equation}
    F_{s;i,j}^{\nu,\pm} = \braket{\Psi_{s;i,j}^{\nu,\pm}| X_{\mathrm{anc}}\otimes\overline\Sigma_s |\Psi_{s;i,j}^{\nu,\pm}}, \; \nu\in\{1,2\}. \label{eq:shift-term}
\end{equation}
The parameter-shift rule~\cite{schuld2019evaluating,wierichs2022general} and the chain rule then give
\begin{equation}
    \begin{aligned}
    \frac{\partial\widetilde B_{s;i,j}^{\mathrm{qu}}}{\partial\theta}
    &= \frac{\partial\varphi_1}{\partial\theta} \frac{\partial}{\partial\varphi_1} \braket{\Psi_{s;i,j}| X_{\mathrm{anc}}\otimes\overline\Sigma_s |\Psi_{s;i,j}} \\
    &\quad+ \frac{\partial\varphi_2}{\partial\theta} \frac{\partial}{\partial\varphi_2} \braket{\Psi_{s;i,j}| X_{\mathrm{anc}}\otimes\overline\Sigma_s |\Psi_{s;i,j}} \\
    &= \frac14 \left( F_{s;i,j}^{1,+} - F_{s;i,j}^{1,-} - F_{s;i,j}^{2,+} + F_{s;i,j}^{2,-} \right). \label{eq:shift-rule}
    \end{aligned}
\end{equation}
Each $F_{s;i,j}^{\nu,\pm}$ can be estimated by averaging the weighted measurement outcomes. For an $r \times r$ raw block with $P_{\mathrm{blk}} = 2(2L+1)\lceil \log_2 r \rceil$ trainable angles across the two PQCs, evaluating the full Jacobian entails $4r^2 P_{\mathrm{blk}}$ shifted circuit settings. Including the unshifted block estimate gives a total of $r^2(4P_{\mathrm{blk}}+1)N$ circuit executions per optimizer step, with $N$ shots per setting. The resulting blocks and their parameter derivatives can be cached and reused across tokens and examples until the next parameter update.

%In this work, we simulate $\widetilde B_s^{\mathrm{qu}}$ by directly evaluating its defining matrix expression (Eq. (\ref{eq:qsa})). Constructing the two circuit unitaries requires $\mathcal{O}(Lr^2\log r)$ operations, followed by $\mathcal{O}(r^3)$ operations using conventional dense matrix multiplication. The total cost of this explicit classical implementation is therefore $\mathcal{O}(Lr^2\log r+r^3)$. Gradients are obtained by automatic differentiation through this matrix computation. 

\section{Experiments}
\label{sec:experiments}
%% ====================================================================

\begin{table*}[!t]
\centering
\caption{Downstream task performance on CPsyCoun and CH-R1-Math.
The best value in each column is shown in bold and underlined.
Tied best values receive the same formatting. Higher scores are better.}
\label{tab:task-results}
\small
\renewcommand{\arraystretch}{1.2}
\setlength{\tabcolsep}{4pt}
\begin{tabular}{l|cccc|cccc}
\toprule
\multirow{2}{*}{\textbf{Method}}
& \multicolumn{4}{c|}{\textbf{CPsyCoun}}
& \multicolumn{4}{c}{\textbf{CH-R1-Math}} \\
\cmidrule(lr){2-5} \cmidrule(lr){6-9}
& BLEU-4 & ROUGE-1 & ROUGE-2 & ROUGE-L
& CTC (\%) & AC (\%) & Accuracy (\%) & Strict (\%) \\
\midrule
QSA
& 14.58 & 41.84 & 21.14 & 32.29
& \underline{\textbf{100.0}} & 50.0 & 82.0 & 48.0 \\
MBSA
& \underline{\textbf{15.27}}
& \underline{\textbf{44.34}}
& \underline{\textbf{22.64}}
& \underline{\textbf{33.14}}
& 96.0
& \underline{\textbf{72.0}}
& \underline{\textbf{88.0}}
& \underline{\textbf{68.0}} \\
\midrule
QPA~\cite{liu2025quantum}
& 3.76 & 26.60 & 11.41 & 19.69
& \underline{\textbf{100.0}} & 28.0 & 84.0 & 28.0 \\
HPQS~\cite{liu2025hybrid}
& 3.99 & 28.72 & 10.89 & 20.13
& \underline{\textbf{100.0}} & 34.0
& \underline{\textbf{88.0}} & 32.0 \\
QTHA~\cite{kong2025quantum}
& 11.28 & 37.12 & 18.41 & 29.98
& \underline{\textbf{100.0}} & 46.0 & 86.0 & 40.0 \\
QAA~\cite{roh2025quantum}
& 3.33 & 27.51 & 9.84 & 17.73
& \underline{\textbf{100.0}} & 34.0 & 84.0 & 32.0 \\
LoRA~\cite{hu2021lora}
& 8.45 & 31.76 & 14.72 & 25.07
& \underline{\textbf{100.0}} & 42.0 & 82.0 & 40.0 \\
Spectral Adapter$^{\mathrm{R}}$~\cite{zhang2024spectral}
& 12.99 & 40.61 & 20.67 & 31.21
& \underline{\textbf{100.0}} & 42.0 & 84.0 & 40.0 \\
SVFT~\cite{lingam2024svft}
& 5.04 & 30.21 & 10.74 & 20.05
& \underline{\textbf{100.0}} & 42.0 & 86.0 & 38.0 \\
\bottomrule
\end{tabular}
\end{table*}

\begin{table*}[!t]
\centering
\caption{Test perplexity (PPL) and trainable parameter counts.
The best value in each column is shown in bold and underlined.
Tied best values receive the same formatting.
Lower PPL and fewer trainable parameters are better.}
\label{tab:ppl-results}
\small
\renewcommand{\arraystretch}{1.2}
\setlength{\tabcolsep}{6pt}
\begin{tabular}{l|cccc}
\toprule
\textbf{Method}
& \shortstack{\textbf{CPsyCoun}\\\textbf{PPL}}
& \shortstack{\textbf{CH-R1-Math}\\\textbf{PPL}}
& \shortstack{\textbf{R1-Distill-SFT}\\\textbf{PPL}}
& \shortstack{\textbf{Trainable}\\\textbf{parameters}} \\
\midrule
QSA
& 4.89 & 1.43 & 1.63
& \underline{\textbf{94,080}} \\
MBSA
& \underline{\textbf{4.47}}
& \underline{\textbf{1.40}}
& \underline{\textbf{1.57}}
& 1,204,224 \\
\midrule
QPA~\cite{liu2025quantum}
& 12.77 & 1.53 & 1.81 & 106,560 \\
HPQS~\cite{liu2025hybrid}
& 15.17 & 1.57 & 1.79 & 141,585 \\
QTHA~\cite{kong2025quantum}
& 5.36 & 1.43 & 1.64 & 298,256 \\
QAA~\cite{roh2025quantum}
& 40.78 & 1.67 & 1.88 & 1,205,232 \\
LoRA~\cite{hu2021lora}
& 6.63 & 1.47 & 1.69 & 1,261,568 \\
Spectral Adapter$^{\mathrm{R}}$~\cite{zhang2024spectral}
& 4.70 & 1.42 & 1.61 & 100,352 \\
SVFT~\cite{lingam2024svft}
& 21.74 & 1.64 & 1.85 & 17,451,140 \\
\bottomrule
\end{tabular}
\end{table*}

\subsection{Settings}
\label{sec:settings}
Following~\cite{kong2025quantum}, we adopt three datasets to evaluate the proposed MBSA and QSA: CPsyCoun~\cite{zhang2024cpsycoun} for dialogue generation, the mathematical subset of CH-R1-Math~\cite{liu2025chinese} for mathematical reasoning, and R1-Distill-SFT~\cite{madhusudhan2025millions} for language modeling on mathematical instruction data. Each dataset comprises 270 training, 30 validation, and 50 held-out test examples.

We evaluate CPsyCoun using BLEU-4 \cite{papineni2002bleu} and ROUGE-1, ROUGE-2, and ROUGE-L \cite{lin2004rouge}. For CH-R1-Math, Chain-of-Thought Completeness (CTC) and Answer Completeness (AC) assess response-format compliance, while Accuracy checks whether the reference answer appears in the generated response and Strict requires normalized exact matching after answer extraction. Perplexity (PPL) is reported on all three datasets. Detailed metric definitions, tokenization procedures, and scoring rules are provided in Appendix~\ref{app:metrics}.

We use Qwen2-7B-Instruct~\cite{DBLP:journals/corr/abs-2407-10671} as the pretrained backbone for CPsyCoun and DeepSeek-R1-Distill-Qwen-7B~\cite{guo2025deepseek} for both CH-R1-Math and R1-Distill-SFT. They share the Qwen-family decoder-only Transformer architecture.

We compare the proposed adapters  with seven PEFT baselines: four quantum-assisted methods, QPA~\cite{liu2025quantum}, HPQS~\cite{liu2025hybrid}, QTHA~\cite{kong2025quantum}, and QAA~\cite{roh2025quantum}; two classical spectral adaptation methods, Spectral Adapter$^\mathrm{R}$~\cite{zhang2024spectral} and SVFT~\cite{lingam2024svft}, which use the singular-vector structure of pretrained weights; and LoRA, a standard classical baseline that learns additive low-rank weight updates.

We apply the two proposed adapters to the query, key, value, and output projections in the attention modules and the gate, up, and down projections in the feed-forward networks across all 28 Transformer layers, yielding 196 adapted modules per model. Both methods use $S=12$ spectral blocks of width $r=16$ per adapted projection, covering the leading $Sr=192$ singular directions. Each QSA block uses two independent 4-qubit PQCs, each with $L=2$ variational layers. The pretrained backbone weights remain frozen, and only the adapter parameters are optimized. 

We use the public implementations of QPA, Spectral Adapter$^\mathrm{R}$, SVFT, and LoRA, and reproduce HPQS, QTHA, and QAA following their original papers. LoRA targets the query and value projections with a weight-update decomposition rank of 4, scaling hyperparameter $\alpha=16$, and zero dropout. Spectral Adapter$^\mathrm{R}$ and SVFT target the same seven projection types as the proposed adapters. Spectral Adapter$^\mathrm{R}$ uses one block of 16 leading singular directions with zero-initialized Cayley generators. SVFT learns sparse coefficients for outer products of frozen singular vectors, using random off-diagonal selection with a sparsity setting of 16 and a gate that controls update strength. QAA applies a 12-qubit PQC with amplitude encoding to the attention output projection. QTHA targets the query and value projections with MPO bond dimension 4 and intermediate dimension 224. It shares QSA’s variational circuit architecture, with angle-encoded intermediate features as its input state. QPA and HPQS generate LoRA weights for the language modeling head, using a weight-update decomposition rank of 4 and dropout 0.05. Their parameter generators use the 8-layer real-amplitude circuits described in the original papers. QPA maps circuit measurement probabilities to LoRA coefficients through a classical network. HPQS equally combines parameter estimates from quantum and classical branches, using MPS mappings with bond dimensions of 10 and 4, respectively.

For all methods, we use 3 training epochs, a maximum sequence length of $1024$ tokens, a batch size of one example per device, and gradient accumulation over eight steps. Training uses the AdamW optimizer~\cite{loshchilov2017decoupled}, a cosine learning-rate schedule with 20 warmup steps, and zero weight decay. When available, we adopt the learning rates specified in the original papers or released implementations; otherwise,we set them empirically. The learning rate is $1\times10^{-3}$ for the two proposed adapters, Spectral Adapter$^\mathrm{R}$, and SVFT; $3\times10^{-4}$ for QAA; $1\times10^{-5}$ for QPA and HPQS; and $5\times10^{-5}$ for QTHA and LoRA.

\subsection{Results}
\label{sec:results}

Table~\ref{tab:task-results} reports results for dialogue generation on CPsyCoun and mathematical reasoning on CH-R1-Math, while Table~\ref{tab:ppl-results} reports test PPL on all three datasets and trainable parameter counts. QSA uses the fewest trainable parameters at 94,080, with reductions of 92.19\% relative to MBSA under matched spectral coverage and 6.25\% relative to Spectral Adapter$^\mathrm{R}$. Through parameter generation, QPA and HPQS achieve the next two smallest parameter counts after QSA and Spectral Adapter$^\mathrm{R}$, with 106,560 and 141,585 trainable parameters, respectively. Both nevertheless yield higher PPL than QSA on all three datasets. QAA uses 1,205,232 trainable parameters, slightly more than MBSA, but records the highest PPL on all three datasets. QTHA outperforms the other quantum-assisted baselines on most reported performance metrics. SVFT and LoRA have the largest and second-largest trainable parameter counts, respectively, but their larger budgets do not yield a consistent performance advantage over the proposed adapters. MBSA achieves the best results on all reported performance metrics except CTC. QSA achieves the best or second-best scores on seven of the eight metrics in Table I, with Accuracy for CH-R1-Math as the exception. For PPL, however, QSA remains close to Spectral Adapter$^\mathrm{R}$, with values only 0.19, 0.01, and 0.02 higher on CPsyCoun, CH-R1-Math, and R1-Distill-SFT, respectively. Spectral Adapter$^\mathrm{R}$ consequently ranks ahead of QSA on R1-Distill-SFT, where PPL is the sole performance metric.

On CPsyCoun, the two proposed adapters, MBSA and QSA, occupy the top two positions on BLEU-4, ROUGE-1, ROUGE-2, and ROUGE-L. Their lead across these metrics indicates closer agreement with the reference responses in word choice, local phrasing, and the relative order of shared word sequences. QSA surpasses all seven baselines across these four measures while using fewer trainable parameters. MBSA also achieves the lowest PPL, while QSA’s PPL remains close to that of Spectral Adapter$^\mathrm{R}$. Hence, with a comparable trainable parameter budget, QSA achieves higher generation-overlap scores while incurring a relatively small PPL disadvantage.

On CH-R1-Math, MBSA and QSA achieve the highest and second-highest AC and Strict scores, respectively. Their higher AC scores indicate more frequent use of identifiable answer markers, while their higher Strict scores indicate more frequent exact agreement between extracted and reference answers. CTC is high across all methods, reflecting widespread compliance with the specified reasoning format, with QSA and all seven baselines satisfying these checks on every test example. The Accuracy ranking differs, as MBSA shares the highest score while QSA matches LoRA and remains below the other baselines. QSA’s relative improvements are therefore concentrated in explicit answer formatting and exact extracted-answer matching. Its PPL remains close to that of Spectral Adapter$^\mathrm{R}$, while MBSA again achieves the lowest value.

\section{Conclusion}
\label{sec:conclusion}

To reduce the trainable parameter budget of large language model fine-tuning while retaining effective task adaptation, we introduced MBSA and QSA within a shared spectral adaptation framework. MBSA partitions leading singular directions into independently adapted blocks, reducing the parameter cost of broader spectral coverage. QSA further replaces dense block parameterizations with paired parameterized quantum circuits that construct real-valued spectral blocks through two-sided transformations of frozen singular-value matrices. Initialization compensation preserves the pretrained mapping at initialization. We also formulated a prospective Hadamard-test implementation for estimating block entries and their derivatives on quantum hardware.

Under the evaluated configurations, the adapted models demonstrated stronger reference-aligned dialogue generation and mathematical answer prediction than the tested baselines, with gains over the strongest baseline for each metric ranging from 1.59 to 2.28 BLEU-4 points on CPsyCoun and from 8 to 28 percentage points in Strict accuracy on CH-R1-Math. The task improvements persisted when moving from MBSA’s dense block transformations to QSA’s compact circuit parameterization, supporting effective adaptation with a smaller trainable representation.

Future work will explore how QSA behaves under realistic quantum execution and how it scales toward fault-tolerant regimes. First, we will evaluate QSA under finite-shot Hadamard-test estimation and parameter-shift gradient evaluation to clarify the sampling overhead required to maintain adaptation quality and guide shot-budgeting and block-caching strategies. Second, we will use noisy circuit simulations and small-scale hardware experiments, including assessments of single-block reconstruction fidelity under decoherence and gate noise, to test how hardware imperfections affect spectral-block updates on near-term devices. Third, as quantum error correction matures and fault-tolerant quantum processors become available, we will explore integrating QSA with broader quantum machine learning and quantum-assisted optimization workflows to examine how logical-level execution and hybrid quantum-classical pipelines can be composed. Across near-term and prospective fault-tolerant settings, we seek to identify the regimes in which quantum execution of QSA’s spectral transformations could provide a favorable trade-off among parameter count, shot and circuit costs, noise resilience, and fault-tolerant capabilities.

\begin{acknowledgments}
This work was supported by the Hunan Provincial Major
Science and Technology Research Project
(Grant No.~2026QK2009).
\end{acknowledgments}

\section*{Data Availability}

\textbf{Datasets:}
The CPsyCoun dataset is publicly available at~\cite{cpsycoun_dataset}.
The CH-R1-Math data are drawn from the Chinese DeepSeek-R1 distillation dataset~\cite{liu2025chinese}.
The R1-Distill-SFT dataset is publicly available at~\cite{madhusudhan2025millions}.

\textbf{Pretrained Models:}
The pretrained models used in this work, Qwen2-7B-Instruct and DeepSeek-R1-Distill-Qwen-7B, are publicly available at~\cite{qwen2_7b_instruct,deepseek_r1_distill_qwen_7b}, respectively.

\textbf{Code:}
The source code for MBSA and QSA will be made publicly available upon publication.

\begin{table*}[t]
\begin{CJK*}{UTF8}{gbsn}

\caption{\label{tab:evaluation-metrics}
Evaluation metrics and scoring protocols.
Higher values are better except for PPL.}
\small
\setlength{\tabcolsep}{4pt}

\begin{ruledtabular}
\begin{tabular}{ll}

\textbf{Metric}
& \textbf{Definition and scoring protocol} \\
\colrule

\parbox[t]{0.16\textwidth}{
\raggedright
\textbf{BLEU-4}
}
& \parbox[t]{0.78\textwidth}{
\raggedright
Corpus-level BLEU-4~\cite{papineni2002bleu}
computed using SacreBLEU 2.6.0.
A text is classified as Chinese if basic CJK Unified
Ideographs (U+4E00--U+9FFF) account for more than
30\% of its characters.
The Chinese tokenizer (\texttt{zh}) is used when
at least half of the references are classified as
Chinese; otherwise, the \texttt{13a} tokenizer is used.
Tokenizer selection is based on references only.
} \\[4pt]

\parbox[t]{0.16\textwidth}{
\raggedright
\textbf{ROUGE-1/2/L}
}
& \parbox[t]{0.78\textwidth}{
\raggedright
Custom implementation of ROUGE~\cite{lin2004rouge}
based on unigram overlap, bigram overlap, and longest
common subsequence (LCS), respectively.
For ROUGE-1 and ROUGE-2, overlap counts use the
minimum frequency of each n-gram in the prediction
and reference.
Precision and recall are computed from the overlap,
and their harmonic mean gives the F1 score.
ROUGE-L uses LCS length to compute the corresponding
precision, recall, and F1 score.
Per-sample F1 scores are averaged equally and
multiplied by 100.
Predictions and references are tokenized independently:
texts containing more than 30\% basic Chinese characters
are character-tokenized after removing ordinary spaces;
other texts are lowercased and whitespace-tokenized.
Punctuation is retained.
Empty inputs or insufficient tokens for the
corresponding n-gram receive a score of zero.
} \\[4pt]

\parbox[t]{0.16\textwidth}{
\raggedright
\textbf{CTC (\%)}
}
& \parbox[t]{0.78\textwidth}{
\raggedright
\textbf{Chain-of-Thought Completeness.}
CTC is computed on raw generated responses before
removing \texttt{\textless think\textgreater} sections.
A response passes if it contains a complete
\texttt{\textless think\textgreater...\textless/think\textgreater}
block.
If no complete block is found, an opening
\texttt{\textless think\textgreater} tag without a
closing tag results in failure.
Otherwise, a response passes if either
(i) it contains at least one reasoning keyword and
either a newline or more than 80 characters, or
(ii) it exceeds 120 characters and contains at least
two newlines.
The keywords are
``首先'', ``第一步'', ``因为'', ``所以'',
``step 1'', ``step1'', ``therefore'', and ``thus''.
CTC is the percentage of responses satisfying
these rule-based criteria.
} \\[4pt]

\parbox[t]{0.16\textwidth}{
\raggedright
\textbf{AC (\%)}
}
& \parbox[t]{0.78\textwidth}{
\raggedright
\textbf{Answer Completeness.}
Computed on generated responses after removing
\texttt{\textless think\textgreater} sections.
A response passes if it contains a non-empty,
complete LaTeX boxed answer, or one of the accepted
answer labels followed on the same line by a Chinese
or ASCII colon and non-empty answer text.
Accepted labels are
``最终答案'', ``答案是'', ``Answer'', and
``Final answer''.
AC measures answer-format presence rather than
answer correctness.
} \\[4pt]

\parbox[t]{0.16\textwidth}{
\raggedright
\textbf{Accuracy (\%)}
}
& \parbox[t]{0.78\textwidth}{
\raggedright
Percentage of responses in which the normalized
reference answer appears as a substring anywhere
in the normalized generated response.
The reference answer is extracted using the same
answer-extraction procedure as Strict.
Samples without an extractable reference answer
are excluded from the denominator.
Accuracy measures normalized substring matching
rather than exact answer matching.
} \\[4pt]

\parbox[t]{0.16\textwidth}{
\raggedright
\textbf{Strict (\%)}
}
& \parbox[t]{0.78\textwidth}{
\raggedright
Percentage of exact matches between extracted
and normalized predictions and reference answers.
Extraction selects the last complete LaTeX boxed
answer; if none is available, it selects the first
accepted answer label followed by a same-line colon
and non-empty answer text.
Normalization trims boundary whitespace and dollar
signs; removes leading colons, ASCII commas,
ordinary spaces, the LaTeX commands \texttt{\textbackslash
mathrm} and \texttt{\textbackslash mathbf}, braces,
and backslashes; and converts the result to lowercase.
The same extraction and normalization procedures
are applied to predictions and references.
Samples without an extractable reference answer
are excluded from the denominator, while failed
prediction extraction counts as incorrect.
} \\[4pt]

\parbox[t]{0.16\textwidth}{
\raggedright
\textbf{Perplexity (PPL)}
}
& \parbox[t]{0.78\textwidth}{
\raggedright
$\mathrm{PPL}=\exp(\mathcal L_{\mathrm{resp}})$,
where $\mathcal L_{\mathrm{resp}}$ is the
token-weighted mean cross-entropy loss over
reference-response tokens on the held-out test split.
The model predicts each response token conditioned
on the prompt and preceding reference-response tokens
using teacher forcing.
Prompt tokens are excluded from the loss.
Evaluation uses a maximum sequence length of
1024 tokens.
} \\

\end{tabular}
\end{ruledtabular}

\end{CJK*}
\end{table*}

\appendix
\section{Evaluation Metrics and Scoring Protocols}\label{app:metrics}
BLEU-4 and ROUGE are reported on CPsyCoun; CTC, AC, Accuracy, and Strict are reported on CH-R1-Math; and PPL is reported on all three datasets. The metric definitions and scoring protocols are summarized in Table~\ref{tab:evaluation-metrics}. Higher values are better except for PPL.

\bibliography{ref}

@article{zhang2024spectral,
  title={Spectral adapter: Fine-tuning in spectral space},
  author={Zhang, Fangzhao and Pilanci, Mert},
  journal={arXiv preprint arXiv:2405.13952},
  year={2024}
}

@article{hu2021lora,
  title={Lora: Low-rank adaptation of large language models},
  author={Hu, Edward J and Shen, Yelong and Wallis, Phillip and Allen-Zhu, Zeyuan and Li, Yuanzhi and Wang, Shean and Wang, Lu and Chen, Weizhu},
  journal={arXiv preprint arXiv:2106.09685},
  year={2021}
}

@inproceedings{liu2024parameter,
  title={Parameter-efficient orthogonal finetuning via butterfly factorization},
  author={Liu, Weiyang and Qiu, Zeju and Feng, Yao and Xiu, Yuliang and Xue, Yuxuan and Yu, Longhui and Feng, Haiwen and Liu, Zhen and Heo, Juyeon and Peng, Songyou and others},
  booktitle={International Conference on Learning Representations},
  volume={2024},
  pages={38317--38350},
  year={2024}
}

@article{qiu2023controlling,
  title={Controlling text-to-image diffusion by orthogonal finetuning},
  author={Qiu, Zeju and Liu, Weiyang and Feng, Haiwen and Xue, Yuxuan and Feng, Yao and Liu, Zhen and Zhang, Dan and Weller, Adrian and Sch{\"o}lkopf, Bernhard},
  journal={Advances in neural information processing systems},
  volume={36},
  pages={79320--79362},
  year={2023}
}

@article{lingam2024svft,
  title={Svft: Parameter-efficient fine-tuning with singular vectors},
  author={Lingam, Vijay and Tejaswi, Atula and Vavre, Aditya and Shetty, Aneesh and Gudur, Gautham K and Ghosh, Joydeep and Dimakis, Alex and Choi, Eunsol and Bojchevski, Aleksandar and Sanghavi, Sujay},
  journal={Advances in neural information processing systems},
  volume={37},
  pages={41425--41446},
  year={2024}
}

@article{liu2022few,
  title={Few-shot parameter-efficient fine-tuning is better and cheaper than in-context learning},
  author={Liu, Haokun and Tam, Derek and Muqeeth, Mohammed and Mohta, Jay and Huang, Tenghao and Bansal, Mohit and Raffel, Colin},
  journal={Advances in neural information processing systems},
  volume={35},
  pages={1950--1965},
  year={2022}
}

@article{wierichs2022general,
  title={General parameter-shift rules for quantum gradients},
  author={Wierichs, David and Izaac, Josh and Wang, Cody and Lin, Cedric Yen-Yu},
  journal={Quantum},
  volume={6},
  pages={677},
  year={2022},
  publisher={Verein zur F{\"o}rderung des Open Access Publizierens in den Quantenwissenschaften}
}

@article{schuld2019evaluating,
  title={Evaluating analytic gradients on quantum hardware},
  author={Schuld, Maria and Bergholm, Ville and Gogolin, Christian and Izaac, Josh and Killoran, Nathan},
  journal={Physical Review A},
  volume={99},
  number={3},
  pages={032331},
  year={2019},
  publisher={APS}
}

@inproceedings{li2021prefix,
  title={Prefix-tuning: Optimizing continuous prompts for generation},
  author={Li, Xiang Lisa and Liang, Percy},
  booktitle={Proceedings of the 59th annual meeting of the association for computational linguistics and the 11th international joint conference on natural language processing (volume 1: Long papers)},
  pages={4582--4597},
  year={2021}
}

@article{kong2025quantum,
  title={Quantum-enhanced llm efficient fine tuning},
  author={Kong, Xiaofei and Li, Lei and Chen, Zhaoyun and Xue, Cheng and Xu, Xiaofan and Liu, Huanyu and Wu, Yuchun and Fang, Yuan and Fang, Han and Chen, Kejiang and others},
  journal={arXiv preprint arXiv:2503.12790},
  year={2025}
}

@article{chen2024quanta,
  title={Quanta: Efficient high-rank fine-tuning of llms with quantum-informed tensor adaptation},
  author={Chen, Zhuo and Dangovski, Rumen and Loh, Charlotte and Dugan, Owen and Luo, Di and Solja{\v{c}}i{\'c}, Marin},
  journal={Advances in Neural Information Processing Systems},
  volume={37},
  pages={92210--92245},
  year={2024}
}

@inproceedings{liu2025quantum,
  title={A quantum circuit-based compression perspective for parameter-efficient learning},
  author={Liu, Chen-Yu and Yang, Chao-Han Huck and Goan, Hsi-Sheng and Hsieh, Min-Hsiu},
  booktitle={International Conference on Learning Representations},
  volume={2025},
  pages={49118--49142},
  year={2025}
}

@article{liu2025hybrid,
  title={Hybrid Parameterized Quantum States for Variational Quantum Learning},
  author={Liu, Chen-Yu},
  journal={arXiv preprint arXiv:2505.16676},
  year={2025}
}

@inproceedings{roh2025quantum,
  title={Quantum-amplitude embedded adaptation for parameter-efficient fine-tuning in large language models},
  author={Roh, Emily Jimin and Kim, Joongheon},
  booktitle={Proceedings of the 34th ACM International Conference on Information and Knowledge Management},
  pages={5171--5175},
  year={2025}
}

@article{ding2023parameter,
  title={Parameter-efficient fine-tuning of large-scale pre-trained language models},
  author={Ding, Ning and Qin, Yujia and Yang, Guang and Wei, Fuchao and Yang, Zonghan and Su, Yusheng and Hu, Shengding and Chen, Yulin and Chan, Chi-Min and Chen, Weize and others},
  journal={Nature machine intelligence},
  volume={5},
  number={3},
  pages={220--235},
  year={2023},
  publisher={Nature Publishing Group UK, London}
}

@article{han2024parameter,
  title={Parameter-efficient fine-tuning for large models: A comprehensive survey},
  author={Han, Zeyu and Gao, Chao and Liu, Jinyang and Zhang, Jeff and Zhang, Sai Qian},
  journal={arXiv preprint arXiv:2403.14608},
  year={2024}
}

@inproceedings{houlsby2019parameter,
  title={Parameter-efficient transfer learning for NLP},
  author={Houlsby, Neil and Giurgiu, Andrei and Jastrzebski, Stanislaw and Morrone, Bruna and De Laroussilhe, Quentin and Gesmundo, Andrea and Attariyan, Mona and Gelly, Sylvain},
  booktitle={International conference on machine learning},
  pages={2790--2799},
  year={2019},
  organization={PMLR}
}

@article{he2021towards,
  title={Towards a unified view of parameter-efficient transfer learning},
  author={He, Junxian and Zhou, Chunting and Ma, Xuezhe and Berg-Kirkpatrick, Taylor and Neubig, Graham},
  journal={arXiv preprint arXiv:2110.04366},
  year={2021}
}

@inproceedings{lester2021power,
  title={The power of scale for parameter-efficient prompt tuning},
  author={Lester, Brian and Al-Rfou, Rami and Constant, Noah},
  booktitle={Proceedings of the 2021 conference on empirical methods in natural language processing},
  pages={3045--3059},
  year={2021}
}

@article{liu2024dora,
  title={Dora: Weight-decomposed low-rank adaptation},
  author={Liu, Shih-Yang and Wang, Chien-Yi and Yin, Hongxu and Molchanov, Pavlo and Wang, Yu-Chiang Frank and Cheng, Kwang-Ting and Chen, Min-Hung},
  journal={arXiv preprint arXiv:2402.09353},
  year={2024}
}

@inproceedings{zaken2022bitfit,
  title={Bitfit: Simple parameter-efficient fine-tuning for transformer-based masked language-models},
  author={Zaken, Elad Ben and Goldberg, Yoav and Ravfogel, Shauli},
  booktitle={Proceedings of the 60th Annual Meeting of the Association for Computational Linguistics (Volume 2: Short Papers)},
  pages={1--9},
  year={2022}
}

@article{DBLP:journals/corr/abs-2407-10671,
  author       = {An Yang and
                  Baosong Yang and
                  Binyuan Hui and
                  Bo Zheng and
                  Bowen Yu and
                  Chang Zhou and
                  Chengpeng Li and
                  Chengyuan Li and
                  Dayiheng Liu and
                  Fei Huang and
                  Guanting Dong and
                  Haoran Wei and
                  Huan Lin and
                  Jialong Tang and
                  Jialin Wang and
                  Jian Yang and
                  Jianhong Tu and
                  Jianwei Zhang and
                  Jianxin Ma and
                  Jianxin Yang and
                  Jin Xu and
                  Jingren Zhou and
                  Jinze Bai and
                  Jinzheng He and
                  Junyang Lin and
                  Kai Dang and
                  Keming Lu and
                  Keqin Chen and
                  Kexin Yang and
                  Mei Li and
                  Mingfeng Xue and
                  Na Ni and
                  Pei Zhang and
                  Peng Wang and
                  Ru Peng and
                  Rui Men and
                  Ruize Gao and
                  Runji Lin and
                  Shijie Wang and
                  Shuai Bai and
                  Sinan Tan and
                  Tianhang Zhu and
                  Tianhao Li and
                  Tianyu Liu and
                  Wenbin Ge and
                  Xiaodong Deng and
                  Xiaohuan Zhou and
                  Xingzhang Ren and
                  Xinyu Zhang and
                  Xipin Wei and
                  Xuancheng Ren and
                  Xuejing Liu and
                  Yang Fan and
                  Yang Yao and
                  Yichang Zhang and
                  Yu Wan and
                  Yunfei Chu and
                  Yuqiong Liu and
                  Zeyu Cui and
                  Zhenru Zhang and
                  Zhifang Guo and
                  Zhihao Fan},
  title        = {Qwen2 Technical Report},
  journal      = {CoRR},
  volume       = {abs/2407.10671},
  year         = {2024},
  url          = {https://doi.org/10.48550/arXiv.2407.10671},
  doi          = {10.48550/ARXIV.2407.10671},
  eprinttype   = {arXiv},
  eprint       = {2407.10671},
}

@misc{qwen2_7b_instruct,
  title={{Qwen2-7B-Instruct}},
  author={{Qwen Team}},
  year={2024},
  howpublished={Hugging Face},
  url={https://huggingface.co/Qwen/Qwen2-7B-Instruct}
}

@inproceedings{zhang2024cpsycoun,
  title={Cpsycoun: A report-based multi-turn dialogue reconstruction and evaluation framework for chinese psychological counseling},
  author={Zhang, Chenhao and Li, Renhao and Tan, Minghuan and Yang, Min and Zhu, Jingwei and Yang, Di and Zhao, Jiahao and Ye, Guancheng and Li, Chengming and Hu, Xiping},
  booktitle={Findings of the Association for Computational Linguistics: ACL 2024},
  pages={13947--13966},
  year={2024}
}

@misc{cpsycoun_dataset,
  title={{CPsyCounD} Dataset},
  author={Zhang, Chenhao and Li, Renhao and Tan, Minghuan and Yang, Min and Zhu, Jingwei and Yang, Di and Zhao, Jiahao and Ye, Guancheng and Li, Chengming and Hu, Xiping},
  year={2024},
  howpublished={Hugging Face},
  url={https://huggingface.co/datasets/CAS-SIAT-XinHai/CPsyCoun}
}

@inproceedings{papineni2002bleu,
  title={Bleu: a method for automatic evaluation of machine translation},
  author={Papineni, Kishore and Roukos, Salim and Ward, Todd and Zhu, Wei-Jing},
  booktitle={Proceedings of the 40th annual meeting of the Association for Computational Linguistics},
  pages={311--318},
  year={2002}
}

@inproceedings{lin2004rouge,
  title={Rouge: A package for automatic evaluation of summaries},
  author={Lin, Chin-Yew},
  booktitle={Text summarization branches out},
  pages={74--81},
  year={2004}
}

@article{guo2025deepseek,
  title={DeepSeek-R1 incentivizes reasoning in LLMs through reinforcement learning},
  author={Guo, Daya and Yang, Dejian and Zhang, Haowei and Song, Junxiao and Wang, Peiyi and Zhu, Qihao and Xu, Runxin and Zhang, Ruoyu and Ma, Shirong and Bi, Xiao and others},
  journal={Nature},
  volume={645},
  number={8081},
  pages={633--638},
  year={2025},
  publisher={Nature Publishing Group UK, London}
}

@misc{deepseek_r1_distill_qwen_7b,
  title={{DeepSeek-R1-Distill-Qwen-7B}},
  author={{DeepSeek-AI}},
  year={2025},
  howpublished={Hugging Face},
  url={https://huggingface.co/deepseek-ai/DeepSeek-R1-Distill-Qwen-7B}
}

@article{cerezo2021variational,
  title={Variational quantum algorithms},
  author={Cerezo, Marco and Arrasmith, Andrew and Babbush, Ryan and Benjamin, Simon C and Endo, Suguru and Fujii, Keisuke and McClean, Jarrod R and Mitarai, Kosuke and Yuan, Xiao and Cincio, Lukasz and others},
  journal={Nature Reviews Physics},
  volume={3},
  number={9},
  pages={625--644},
  year={2021},
  publisher={Nature Publishing Group UK, London}
}

@article{martin2021implicit,
  title={Implicit self-regularization in deep neural networks: Evidence from random matrix theory and implications for learning},
  author={Martin, Charles H and Mahoney, Michael W},
  journal={Journal of Machine Learning Research},
  volume={22},
  number={165},
  pages={1--73},
  year={2021}
}

@article{merullo2024talking,
  title={Talking heads: Understanding inter-layer communication in transformer language models},
  author={Merullo, Jack and Eickhoff, Carsten and Pavlick, Ellie},
  journal={Advances in Neural Information Processing Systems},
  volume={37},
  pages={61372--61418},
  year={2024}
}

@inproceedings{cancedda2024spectral,
  title={Spectral filters, dark signals, and attention sinks},
  author={Cancedda, Nicola},
  booktitle={Proceedings of the 62nd Annual Meeting of the Association for Computational Linguistics (Volume 1: Long Papers)},
  pages={4792--4808},
  year={2024}
}

@article{pan2024dissecting,
  title={Dissecting query-key interaction in vision transformers},
  author={Pan, Xu and Philip, Aaron and Xie, Ziqian and Schwartz, Odelia},
  journal={arXiv preprint arXiv:2405.14880},
  year={2024}
}

@inproceedings{koike2025quantum,
  title={Quantum-PEFT: Ultra parameter-efficient fine-tuning},
  author={Koike-Akino, Toshiaki and Tonin, Francesco and Wu, Yongtao and Wu, Frank Zhengqing and Candogan, Leyla Naz and Cevher, Volkan},
  booktitle={International Conference on Learning Representations},
  volume={2025},
  pages={31581--31602},
  year={2025}
}

@inproceedings{balazy2024lora,
  title={Lora-xs: Low-rank adaptation with extremely small number of parameters},
  author={Ba{\l}azy, Klaudia and Banaei, Mohammadreza and Aberer, Karl and Tabor, Jacek},
  booktitle={ECAI 2025: 28th European Conference on Artificial Intelligence 25-30 October 2025, Bologna, Italy-Including 14th Conference on Prestigious Applications of Intelligent Systems (PAIS 2025) Proceedings},
  pages={3194--3201},
  year={2024},
  organization={SAGE Publications, 1 Oliver's Yard, 55 City Road, London, EC1Y 1SP}
}

@article{shor1999polynomial,
  title={Polynomial-time algorithms for prime factorization and discrete logarithms on a quantum computer},
  author={Shor, Peter W},
  journal={SIAM review},
  volume={41},
  number={2},
  pages={303--332},
  year={1999},
  publisher={SIAM}
}

@inproceedings{grover1996fast,
  title={A fast quantum mechanical algorithm for database search},
  author={Grover, Lov K},
  booktitle={Proceedings of the twenty-eighth annual ACM symposium on Theory of computing},
  pages={212--219},
  year={1996}
}

@article{harrow2009quantum,
  title={Quantum algorithm for linear systems of equations},
  author={Harrow, Aram W and Hassidim, Avinatan and Lloyd, Seth},
  journal={Physical review letters},
  volume={103},
  number={15},
  pages={150502},
  year={2009},
  publisher={APS}
}

@article{preskill2018quantum,
  title={Quantum computing in the NISQ era and beyond},
  author={Preskill, John},
  journal={Quantum},
  volume={2},
  pages={79},
  year={2018},
  publisher={Verein zur F{\"o}rderung des Open Access Publizierens in den Quantenwissenschaften}
}

@article{schollwock2011density,
  title={The density-matrix renormalization group in the age of matrix product states},
  author={Schollw{\"o}ck, Ulrich},
  journal={Annals of physics},
  volume={326},
  number={1},
  pages={96--192},
  year={2011},
  publisher={Elsevier}
}

@article{zhang2023adalora,
  title={Adalora: Adaptive budget allocation for parameter-efficient fine-tuning},
  author={Zhang, Qingru and Chen, Minshuo and Bukharin, Alexander and Karampatziakis, Nikos and He, Pengcheng and Cheng, Yu and Chen, Weizhu and Zhao, Tuo},
  journal={arXiv preprint arXiv:2303.10512},
  year={2023}
}

@inproceedings{kopiczko2024vera,
  title={Vera: Vector-based random matrix adaptation},
  author={Kopiczko, Dawid and Blankevoort, Tijmen and Asano, Yuki},
  booktitle={International Conference on Learning Representations},
  volume={2024},
  pages={6815--6835},
  year={2024}
}

@article{loshchilov2017decoupled,
  title={Decoupled weight decay regularization},
  author={Loshchilov, Ilya and Hutter, Frank},
  journal={arXiv preprint arXiv:1711.05101},
  year={2017}
}

@article{hayou2024lora+,
  title={Lora+: Efficient low rank adaptation of large models},
  author={Hayou, Soufiane and Ghosh, Nikhil and Yu, Bin},
  journal={arXiv preprint arXiv:2402.12354},
  year={2024}
}

@inproceedings{liu2025typhoon,
  title={Quantum-enhanced parameter-efficient learning for typhoon trajectory forecasting},
  author={Liu, Chen-Yu and Chen, Kuan-Cheng and Chen, Yi-Chien and Chen, Samuel Yen-Chi and Huang, Wei-Hao and Huang, Wei-Jia and Chang, Yen-Jui},
  booktitle={2025 IEEE International Conference on Quantum Computing and Engineering (QCE)},
  volume={1},
  pages={2046--2056},
  year={2025},
  organization={IEEE}
}

@article{raj2025quic,
  title={QuIC: quantum-inspired compound adapters for parameter efficient fine-tuning},
  author={Raj, Snehal and Coyle, Brian},
  journal={arXiv preprint arXiv:2502.06916},
  year={2025}
}

@misc{liu2025chinese,
  title={The Chinese Dataset Distilled from {DeepSeek-R1-671B}},
  author={Liu, Cong and Wang, Zhong and Shen, ShengYu and Peng, Jialiang and Zhang, Xiaoli and Du, ZhenDong and Wang, YaFang},
  year={2025},
  howpublished={Hugging Face},
  url={https://huggingface.co/datasets/Congliu/Chinese-DeepSeek-R1-Distill-data-110k}
}

@misc{madhusudhan2025millions,
  title={Millions Scale Dataset Distilled from {R1-32B}},
  author={Madhusudhan, Sathwik Tejaswi and Radhakrishna, Shruthan and Mehta, Jash and Liang, Toby},
  year={2025},
  howpublished={Hugging Face},
  url={https://huggingface.co/datasets/ServiceNow-AI/R1-Distill-SFT}
}

@article{google2023suppressing,
  title={Suppressing quantum errors by scaling a surface code logical qubit},
  journal={Nature},
  volume={614},
  number={7949},
  pages={676--681},
  year={2023},
  publisher={Nature Publishing Group UK, London}
}

@article{google2025quantum,
  title={Quantum error correction below the surface code threshold},
  journal={Nature},
  volume={638},
  number={8052},
  pages={920--926},
  year={2025},
  publisher={Nature Publishing Group UK, London}
}

@article{biamonte2017quantum,
  title={Quantum machine learning},
  author={Biamonte, Jacob and Wittek, Peter and Pancotti, Nicola and Rebentrost, Patrick and Wiebe, Nathan and Lloyd, Seth},
  journal={Nature},
  volume={549},
  number={7671},
  pages={195--202},
  year={2017},
  publisher={Nature Publishing Group UK, London}
}

@article{llama2023llama,
  title={Llama: Open and efficient foundation language models},
  author={Llama, Hugo Touvron},
  journal={arXiv preprint arXiv:2407.21783},
  year={2023}
}

@inproceedings{zhang2024llama,
  title={LLaMA-adapter: Efficient fine-tuning of large language models with zero-initialized attention},
  author={Zhang, Renrui and Han, Jiaming and Liu, Chris and Zhou, Aojun and Lu, Pan and Qiao, Yu and Li, Hongsheng and Peng, Gao},
  booktitle={International Conference on Learning Representations},
  volume={2024},
  pages={44389--44418},
  year={2024}
}

@inproceedings{liu2024improved,
  title={Improved baselines with visual instruction tuning},
  author={Liu, Haotian and Li, Chunyuan and Li, Yuheng and Lee, Yong Jae},
  booktitle={2024 IEEE/CVF Conference on Computer Vision and Pattern Recognition (CVPR)},
  pages={26286--26296},
  year={2024},
  organization={IEEE}
}

@inproceedings{lin2014microsoft,
  title={Microsoft coco: Common objects in context},
  author={Lin, Tsung-Yi and Maire, Michael and Belongie, Serge and Hays, James and Perona, Pietro and Ramanan, Deva and Doll{\'a}r, Piotr and Zitnick, C Lawrence},
  booktitle={European conference on computer vision},
  pages={740--755},
  year={2014},
  organization={Springer}
}

@inproceedings{bucciarelli2024personalizing,
  title={Personalizing multimodal large language models for image captioning: an experimental analysis},
  author={Bucciarelli, Davide and Moratelli, Nicholas and Cornia, Marcella and Baraldi, Lorenzo and Cucchiara, Rita},
  booktitle={European conference on computer vision},
  pages={351--368},
  year={2024},
  organization={Springer}
}

@article{mitarai2018quantum,
  title={Quantum circuit learning},
  author={Mitarai, Kosuke and Negoro, Makoto and Kitagawa, Masahiro and Fujii, Keisuke},
  journal={Physical Review A},
  volume={98},
  number={3},
  pages={032309},
  year={2018},
  publisher={APS}
}

@article{benedetti2019parameterized,
  title={Parameterized quantum circuits as machine learning models},
  author={Benedetti, Marcello and Lloyd, Erika and Sack, Stefan and Fiorentini, Mattia},
  journal={Quantum science and technology},
  volume={4},
  number={4},
  pages={043001},
  year={2019},
  publisher={IOP Publishing}
}

@inproceedings{guo2021parameter,
  title={Parameter-efficient transfer learning with diff pruning},
  author={Guo, Demi and Rush, Alexander M and Kim, Yoon},
  booktitle={Proceedings of the 59th annual meeting of the association for computational linguistics and the 11th international joint conference on natural language processing (volume 1: Long papers)},
  pages={4884--4896},
  year={2021}
}

@article{sung2021training,
  title={Training neural networks with fixed sparse masks},
  author={Sung, Yi-Lin and Nair, Varun and Raffel, Colin A},
  journal={Advances in neural information processing systems},
  volume={34},
  pages={24193--24205},
  year={2021}
}

@inproceedings{huang2025hira,
  title={HiRA: Parameter-efficient hadamard high-rank adaptation for large language models},
  author={Huang, Qiushi and Ko, Tom and Zhuang, Zhan and Tang, Lilian and Zhang, Yu},
  booktitle={International Conference on Learning Representations},
  volume={2025},
  pages={29614--29633},
  year={2025}
}

@inproceedings{meng2024pissa,
  title     = {{PiSSA}: Principal Singular Values and Singular
               Vectors Adaptation of Large Language Models},
  author    = {Meng, Fanxu and Wang, Zhaohui and Zhang, Muhan},
  booktitle = {Advances in Neural Information Processing Systems},
  volume    = {37},
  year      = {2024},
  doi       = {10.52202/079017-3846},
  url       = {https://proceedings.neurips.cc/paper_files/paper/2024/hash/db36f4d603cc9e3a2a5e10b93e6428f2-Abstract-Conference.html}
}

@inproceedings{wang2025milora,
  title={Milora: Harnessing minor singular components for parameter-efficient llm finetuning},
  author={Wang, Hanqing and Li, Yixia and Wang, Shuo and Chen, Guanhua and Chen, Yun},
  booktitle={Proceedings of the 2025 Conference of the Nations of the Americas Chapter of the Association for Computational Linguistics: Human Language Technologies (Volume 1: Long Papers)},
  pages={4823--4836},
  year={2025}
}

@article{liu2025quantumtrain,
  title={Quantum-train: Rethinking hybrid quantum-classical machine learning in the model compression perspective},
  author={Liu, Chen-Yu and Kuo, En-Jui and Abraham Lin, Chu-Hsuan and Gemsun Young, Jason and Chang, Yeong-Jar and Hsieh, Min-Hsiu and Goan, Hsi-Sheng},
  journal={Quantum Machine Intelligence},
  volume={7},
  number={2},
  pages={80},
  year={2025},
  publisher={Springer}
}

@article{zhang2019root,
  title={Root mean square layer normalization},
  author={Zhang, Biao and Sennrich, Rico},
  journal={Advances in neural information processing systems},
  volume={32},
  year={2019}
}

@article{shazeer2020glu,
  title={Glu variants improve transformer},
  author={Shazeer, Noam},
  journal={arXiv preprint arXiv:2002.05202},
  year={2020}
}

\end{document}